\documentclass[aps,prl,reprint,longbibliography,superscriptaddress,floatfix]{revtex4-2}
\usepackage{symbols}
\usepackage{xfrac}
\usepackage{amsfonts}
\usepackage{dsfont}
\usepackage{amsmath}
\usepackage{amssymb}
\usepackage{amsthm}
\usepackage{mathtools}
\usepackage{graphicx}
\usepackage[caption=false]{subfig}
\usepackage{floatrow}
\usepackage{color}
\usepackage{bm}
\usepackage[normalem]{ulem}
\usepackage[hidelinks]{hyperref}
\hypersetup{
     colorlinks   = true,
     citecolor    = blue,
     linkcolor    = blue
}
\usepackage{mathptmx}
\usepackage{enumitem}

\usepackage{relsize}
\usepackage{xcolor}
\usepackage{scalerel}
\usepackage{tikz}
\usetikzlibrary{svg.path,calc}
\usepackage{soul}
\definecolor{orcidlogocol}{HTML}{A6CE39}
\tikzset{
  orcidlogo/.pic={
    \fill[orcidlogocol] svg{M256,128c0,70.7-57.3,128-128,128C57.3,256,0,198.7,0,128C0,57.3,57.3,0,128,0C198.7,0,256,57.3,256,128z};
    \fill[white] svg{M86.3,186.2H70.9V79.1h15.4v48.4V186.2z}
                 svg{M108.9,79.1h41.6c39.6,0,57,28.3,57,53.6c0,27.5-21.5,53.6-56.8,53.6h-41.8V79.1z M124.3,172.4h24.5c34.9,0,42.9-26.5,42.9-39.7c0-21.5-13.7-39.7-43.7-39.7h-23.7V172.4z}
                 svg{M88.7,56.8c0,5.5-4.5,10.1-10.1,10.1c-5.6,0-10.1-4.6-10.1-10.1c0-5.6,4.5-10.1,10.1-10.1C84.2,46.7,88.7,51.3,88.7,56.8z};
  }
}
\newcommand\orcid[1]{\href{https://orcid.org/#1}{\mbox{\scalerel*{
\begin{tikzpicture}[yscale=-1,transform shape]
\pic{orcidlogo};
\end{tikzpicture}
\ 
}{|}}}}

\newcommand{\red}[1]{{\color{red} {#1}}}
\newcommand{\stkout}[1]{\ifmmode\red{\text{\sout{\ensuremath{#1}}}}\else \red{\sout{#1}}\fi}
\begin{document}

\title{Universal emergence of quantum interference patterns of massive particles}

\author{Andreu Riera-Campeny \orcid{0000-0003-3260-993X}}
\affiliation{ICFO – Institut de Ciencies Fotoniques, The Barcelona Institute of Science and Technology, Castelldefels, Barcelona 08860, Spain}
\author{Patrick Maurer \orcid{0000-0002-0423-8898}}
\affiliation{Institute for Quantum Optics and Quantum Information of the Austrian Academy of Sciences, 6020 Innsbruck, Austria}
\author{Oriol Romero-Isart \orcid{0000-0003-4006-3391}}
\affiliation{ICFO – Institut de Ciencies Fotoniques, The Barcelona Institute of Science and Technology, Castelldefels, Barcelona 08860, Spain}
\affiliation{ICREA – Institucio Catalana de Recerca i Estudis Avancats, Barcelona 08010, Spain}
\date{\today}

\begin{abstract}
We show that the first appearance of quantum interference in the dynamics of a single particle in the macroscopic quantum regime is restricted to a small set of universal patterns that can be efficiently derived from classical trajectories. Given the inherent challenge of overcoming decoherence in this regime, these patterns are likely to constitute the first signatures of quantum interference observed in experiments with increasingly massive particles evolving in nonharmonic potentials, ranging from matter-wave interferometry to the center-of-mass and librational dynamics of levitated nanoparticles. Combining semiclassical methods with catastrophe theory, we show that these interference patterns are asymptotically Gaussian–Airy or Gaussian–Pearcey functions, fully characterized by three length scales. All three can be computed from classical trajectories, sometimes in closed form. Their interplay determines how the interference patterns scale with the system parameters and yields a dimensionless coherence parameter that quantifies the amount of observable quantum interference. Our results thus uncover a universal and quantitatively predictive description of the emergence of macroscopic quantum interference, providing a foundation for the design and optimization of experiments probing this regime.
\end{abstract}

\maketitle

Observing unambiguous signatures of quantum mechanics in the motion of increasingly massive particles is a central goal of experimental quantum physics. Beyond probing quantum mechanics in an unexplored regime~\cite{Arndt1999, Arndt2014, Fein2019, Pedalino2026}, these efforts are motivated by the possibility of testing models of wave-function collapse~\cite{RomeroIsart2011, Bassi2013}, exploring the interplay between quantum mechanics and gravity~\cite{Lindner2005, Pino2018, Bose2017, Marletto2017, Aspelmeyer2022, Bose2025}, and exploiting macroscopic quantum phenomena for sensing~\cite{Gonzalez-Ballestero2021, Weiss2021, Pedernales2023}. A prominent approach to generating quantum interference with massive particles relies on the quantum evolution of an initially well-localized state in a nonharmonic potential. This approach underlies a broad range of experimental efforts and proposals, from matter-wave interferometry to the center-of-mass and librational dynamics of levitated nanoparticles~\cite{Hornberger2012, Romero-Isart2011, Bateman2014, Romero-Isart2017, Pino2018, Stickler2018, Weiss2021, RodaLlordes2024, Neumeier2024}. Given the inherent challenge of overcoming decoherence in the macroscopic quantum regime, the first appearance of quantum interference during such an evolution is of particular experimental relevance. An intriguing question is whether this first appearance exhibits universal features, irrespective of the details of the underlying potential.

Despite the diversity of physical systems and potentials considered in these efforts, the underlying quantum dynamics share three distinctive characteristics. First, the initial quantum state is highly localized, as a natural consequence of preparing a massive particle in a nearly pure thermal state (e.g., close to the ground state of a harmonic potential)~\cite{Delic2020, Magrini2021, Tebbenjohanns2021, Kamba2022, Ranfagni2022, Piotrowski2023, Dania2025, Troyer2026}. Second, for sufficiently massive particles, the characteristic length scale of the nonharmonic potential governing the subsequent evolution is orders of magnitude larger than the spatial extent of the initial quantum state~\cite{Millen2015, Conangla2020, Dania2021, Hofer2023, Latorre2023}. Third, decoherence severely limits the timescale over which coherent quantum dynamics can be explored~\cite{Romero-Isart2011, Jain2016}. Consequently, the quantum dynamics are initially approximately Gaussian and thus indistinguishable from their classical counterpart in position measurements. Only upon sufficient coherent delocalization does the quantum state become sensitive to the nonharmonicity of the potential, depart from Gaussian dynamics, and eventually exhibit quantum interference in its position probability distribution. While the emergence of quantum interference in this regime has been investigated for specific potentials and protocols through analytical and numerical calculations~\cite{RodaLlordes2024, RodaLlordes2024_2, RieraCampeny2024, Neumeier2024, Rosiek2024, Moore2025}, a universal and quantitatively predictive description would elucidate the common physics underlying these seemingly different scenarios and facilitate the systematic design and optimization of experiments.

\begin{figure*}[th]
  \centering
  \includegraphics[width=\textwidth]{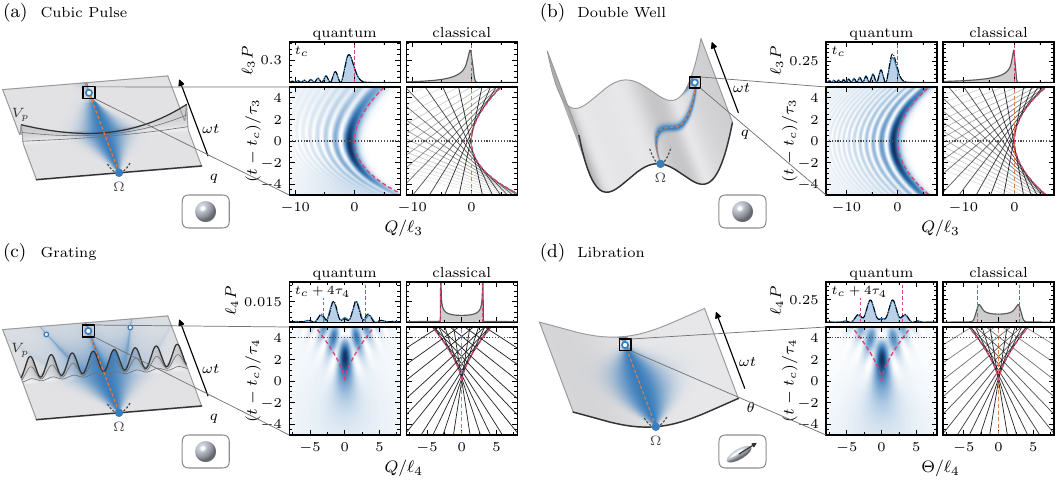}
  \caption{Universal emergence of quantum interference in four physically distinct scenarios, corresponding to folds (top row) and cusps (bottom row), generated by pulsed (left column) and static (right column) potentials.
(a)~Cubic potential pulse, $\pot_p(\pos)=\mass\freq_p^2(\pos^2/2+\pos^3/\ell)$.
(b)~Double-well potential, $\pot(\pos)=(\mass\freq^2/2)[-\pos^2+\pos^4/(2d^2)]$.
(c)~Diffraction grating generated by a standing-wave potential pulse, $\pot_p(\pos)=-V_0\cos(\pos/d)$, extending over several wells.
(d)~Libration of a rotor in the alignment potential $\pot(\theta)=(I\freq^2/2)\sin^2\theta$, where $I$ is the moment of inertia and $\theta$ replaces $\pos$.
In (a) and (c), the pulse of duration $\tau$ acts between two free evolutions of equal duration, $t_1=t_2=1/\freq$, with $\tau\pot_p''(0)=2\mass/t_1$.
In each scenario, \textit{left}: quantum dynamics following release from the ground state of a harmonic potential of frequency $\trapfreq$ (dashed). The surface represents $\pot(\pos,t)$, colored by the exact quantum probability distribution $P(\pos,t)$, normalized to its maximum at each time. The orange dashed line represents the reference trajectory $\poscl(t)$, with filled and open circles marking release and refocusing, respectively. In (c), individual wells generate individual cusps (small circles).
\textit{Middle}: quantum probability distributions in the boxed region, with $Q=\pos-\poscl(t)$, or $\Theta=\theta-\bar\theta(t)$ in (d), in units of $\ell_k$, and time in units of $\tau_k$ ($k=3$ for folds and $k=4$ for cusps). The lower panels show the exact quantum dynamics and the classical caustics (magenta). The upper panels compare the exact quantum probability distributions with the universal predictions of Eq.~\eqref{eq:universal} (dot-dashed), without fitting parameters, at $t_\caustic$ for folds and $t_\caustic+4\tau_4$ for cusps (horizontal dotted lines in the lower panels). The characteristic scales are calculated from classical trajectories (see End Matter).
\textit{Right}: corresponding classical probability distributions (upper panels) and trajectories (lower panels), obtained from the same initial phase-space distribution. Darker trajectories correspond to more probable initial momenta. 
Here, $\heff=10^{-4}$, $\ell=5.4\,d$, $\pos_s=0.1\,d$ in (b), and $\pos_s=0$ otherwise ($\theta_s=0$ in (d)). The ratios $\trapfreq/\freq=100$, $1.5$, $5.4\times10^5$, and $560$ yield $\lgau/\ell_k\approx0.32$, $0.27$, $0.013$, and $0.32$ in (a)--(d), respectively.}
  \label{fig:overview}
\end{figure*}

In this Letter, we show that the first appearance of quantum interference in this regime is restricted to two families of universal patterns that can be efficiently obtained from classical trajectories. The large separation between the length scales characterizing the initial quantum state and the nonharmonic potential naturally leads to an anisotropic semiclassical regime, in which the emergence of quantum interference can be understood using catastrophe theory~\cite{Maslov1981, Berry1979, Littlejohn1986, Thom1975, Arnold1990, Berry1976, BerryUpstill1980}, which has found applications ranging from quantum scattering to many-body physics~\cite{FordWheeler1959, Averbukh2001, ODell2012, Rosenblum2014, Mumford2017, Mossman2021, Kirkby2022}. We establish that the emerging interference patterns are described by Gaussian–Airy or Gaussian–Pearcey functions. Their universality is illustrated in Fig.~\ref{fig:overview} for four physically distinct scenarios: a particle subjected to a cubic potential pulse, a particle evolving in a double-well potential, matter-wave interference generated by a diffraction grating, and the librational dynamics of a rotor in an alignment potential. We further show that these interference patterns are fully characterized by three length scales: the characteristic fringe size, the width of the refocused initial state, and the blurring length associated with decoherence and finite measurement resolution. All three length scales can be computed from classical trajectories, sometimes in closed form. Together with the initial thermal occupation, they determine a single dimensionless coherence parameter that quantifies the amount of observable quantum interference, while the blurring length determines its contrast. Our results thus reveal how the emergence of macroscopic quantum interference can be universally understood and its experimental observability quantitatively predicted and optimized using classical dynamics.

More specifically, we consider the center-of-mass motion of a particle of mass $\mass$ along one dimension, with $[\posop,\momop]=i\hbar$. The particle is prepared in a nearly pure thermal state, with zero mean momentum and mean position $\pos_s$, which can be modeled by the ground state of a harmonic potential of frequency $\trapfreq$. This state has zero-point fluctuations $\zppos=\sqrt{\hbar/(2\mass\trapfreq)}$ and $\zpmom=\hbar/(2\zppos)$. At $t=0$, the particle starts evolving in a general nonharmonic potential $\pot(\pos,t)$. The dynamical evolution in this potential involves a characteristic timescale $1/\freq$ and a characteristic length scale $d$. The experimentally relevant parameter regime considered here is defined by $1/\freq \gg 1/\trapfreq$ (sufficiently long evolution times) and $d\gg\zppos$ (wide potentials). Expressing position, momentum, and time in units of $d$, $\mass\freq d$, and $1/\freq$, respectively, Planck’s constant enters the Schr\"odinger equation only through the dimensionless parameter
\begin{align}
\heff=\frac{\hbar}{\mass\freq d^2},
\label{eq:heff}
\end{align}
which satisfies $\heff \ll 1$ in the macroscopic quantum regime~\cite{ThisSM}. Crucially, the semiclassical regime considered here is characterized not only by the small phase-space area occupied by the initial quantum state, $\zppos\zpmom/(\mass\freq d^2)=\heff/2 \ll 1$, but also by its large aspect ratio. Indeed, the dimensionless zero-point fluctuations, $\zppos/d=\sqrt{(\heff/2)(\freq/\trapfreq)}$ and $\zpmom/(\mass\freq d)=\sqrt{(\heff/2)(\trapfreq/\freq)}$, differ by the large factor $\trapfreq/\freq \gg 1$. In this anisotropic semiclassical regime, the initial quantum state is effectively localized along the line $\pos=\pos_s$ in phase space, while retaining coherence along this line. Such states, associated with a manifold in phase space rather than a single phase-space point, are known as Lagrangian states in semiclassical physics~\cite{Maslov1981, Berry1979, Littlejohn1986, Schubert2012, Maia2008}.

The Lagrangian nature of the initial quantum state allows us to understand the emergence of quantum interference in terms of classical trajectories. Each point $(\pos_s,\mom_\ini)$ along the initial line in phase space defines a classical trajectory, and the reference trajectory $\poscl(t)$ is defined as the one with $\mom_\ini=0$. Within the semiclassical approximation, the wave function at position $\pos$ and time $t$ is expressed as a coherent sum of contributions from the classical trajectories reaching $\pos$ at $t$, with their relative phases determined by their classical actions. This description follows from the leading-order asymptotic solution of the Schr\"odinger equation in the limit $\heff\ll1$, known as the Wentzel--Kramers--Brillouin (WKB) approximation~\cite{Maslov1981, Littlejohn1986, Berry1972, Heller2018} (see also~\cite{ThisSM}). Quantum interference in the position probability distribution thus requires classical trajectories originating from different points along the initial line in phase space to reach the same position at the same time. During the initial coherent delocalization of the quantum state, trajectories with different initial momenta separate in position, and no such interference occurs. Given the limited timescale over which coherent quantum dynamics can be explored in the macroscopic quantum regime, we focus on the first time at which these trajectories meet again. If the potential is expanded to second order around $\poscl(t)$, they all meet at $\pos=\poscl(t_\caustic)$ at a refocusing time $t_\caustic$, when the line in phase space becomes vertical again. The quantum state then refocuses as a Gaussian, without exhibiting interference fringes. The higher-order terms of the potential, however, deform this line in phase space, allowing trajectories with different initial momenta to reach the same position at the same time in the vicinity of $\poscl(t_\caustic)$ and $t_\caustic$. It is in this spatial and temporal region that quantum interference first appears.

The universality of the emerging quantum interference patterns follows from the geometrical properties of the evolving Lagrangian manifold, i.e., the curve into which the classical flow transports the initial line in phase space~\cite{Maslov1981, Berry1979, ThisSM}. The singularities of its projection onto position space are known as caustics~\cite{Berry1976, Littlejohn1992}. By definition of the refocusing time $t_\caustic$, the position at $t_\caustic$ of a classical trajectory launched from $\pos_s$ is independent of its initial momentum $\mom_\ini$ to first order. Consequently, the displacement of the trajectories from the reference trajectory at $t_\caustic$ is governed, to leading order, by the first nonvanishing higher-order term in an expansion in $\mom_\ini$. Generically, this term is quadratic. If the quadratic term vanishes, for instance by symmetry, the cubic term generically dominates instead. These two types of deformation of the Lagrangian manifold give rise to two distinct types of caustics, namely folds and cusps, respectively. Remarkably, catastrophe theory establishes that folds and cusps are the only structurally stable types of singularities in the position--time plane~\cite{Thom1975, Arnold1990, BerryUpstill1980}. In the vicinity of these caustics, the semiclassical description of the wave function in terms of a discrete sum over classical trajectories must be replaced by an integral over their initial momenta~\cite{Chester1957, BerryUpstill1980}. Accounting for the Gaussian weighting of the initial momentum amplitudes, we thus obtain two families of universal wave functions describing the first appearance of quantum interference in the regime considered here: Gaussian--Airy functions for folds and Gaussian--Pearcey functions for cusps~\cite{ThisSM, DLMF36}.

For coherent dynamics, each of these two families of universal interference patterns is fully characterized by two length scales that can be computed from classical trajectories. Specifically, the wave function describing the evolution of the initial ground state near refocusing reads, up to a phase,
\begin{align}
\psi(\pos,t)  \simeq  \frac{(8\pi\lgau^2)^{1/4}}{2\pi\lnl}\int \dd s\exp\left(-\frac{\lgau^2s^2}{\lnl^2}+\frac{is^k}{k}-\frac{i\Delta t s^2}{2\taunl}+\frac{i Q s}{\lnl}\right),
\label{eq:universal}
\end{align}
where $k=3$ ($k=4$) corresponds to the fold (cusp), $Q=\pos-\poscl(t)$, $\Delta t=t-t_\caustic$, and $s$ is proportional to the initial momentum $\mom_\ini$. Depending on the protocol, the form in Eq.~\eqref{eq:universal} may require reversing the sign of $Q$ or $\Delta t$ and complex conjugating the wave function~\cite{ThisSM}.

The two characteristic length scales are the refocused width $\lgau$, determined by the linearized dynamics, and the fringe size $\lnl$, determined by the nonharmonic contribution to the classical action. The latter also sets the characteristic timescale of the interference pattern, $\taunl=\mass\lnl^2/\hbar$. Remarkably, in units of $\lnl$ and $\taunl$, the shape of the interference pattern for a given $k$ depends only on the ratio $\lgau/\lnl$. For $\lgau\gg\lnl$, the position probability distribution approaches a Gaussian of width $\lgau$ at $t_\caustic$, whereas for $\lgau\ll\lnl$, the rescaled wave function approaches the Airy or Pearcey functional form~\cite{DLMF36}. We now describe how to compute these two length scales from the reference trajectory.

To calculate $\lgau$, we consider the classical dynamics linearized around the reference trajectory $\poscl(t)$. A trajectory launched from $(\pos_\ini,\mom_\ini)$ reaches, to first order, $\poscl(t)+\mqq(t)(\pos_\ini-\pos_s)+\mqp(t)\mom_\ini$, where $\mqq(t)$ and $\mqp(t)$ are elements of the stability matrix~\cite{Littlejohn1992}. They are the solutions of the linearized equation of motion
\begin{align}
\mass\ddot y(t)=-\frac{\partial^2\pot}{\partial\pos^2}(\poscl(t),t) y(t),
\label{eq:linear}
\end{align}
with initial conditions $\mqq(0)=1$, $\dot\mqq(0)=0$, $\mqp(0)=0$, and $\mass\dot\mqp(0)=1$. Within this linearization, known as the thawed Gaussian approximation in the quantum description~\cite{Heller1975, Heller2018}, the quantum state remains Gaussian with position variance $\Var{\posop(t)}=\mqq(t)^2\zppos^2+\mqp(t)^2\zpmom^2$. The refocusing time $t_\caustic$ is given by the first positive root of $\mqp(t)=0$. The refocused width is thus
\begin{align}
\lgau = |\mqq_\caustic|\zppos = \frac{\zppos}{\mass|\dot\mqp(t_\caustic)|},
\label{eq:lg}
\end{align}
where $\mqq_\caustic=\mqq(t_\caustic)$ is the rescaling factor and the second equality follows from the conservation of phase-space area under the linearized dynamics.

To calculate $\lnl$, we account for the leading nonharmonic contribution to the classical action. For a trajectory launched from $(\pos_s,\mom_\ini)$, this contribution takes the form $S_k\mom_\ini^k/k!$, where
\begin{align}
S_k=-\int_0^{t_\caustic}\dd t \frac{\partial^k\pot}{\partial\pos^k}(\poscl(t),t) \mqp(t)^k.
\label{eq:Sk}
\end{align}
Typically, $S_3\neq0$ and $k=3$. When $S_3=0$, one generically has $k=4$, for which Eq.~\eqref{eq:Sk} holds provided that $\partial^3\pot/\partial\pos^3$ vanishes along the reference trajectory, and requires an additional term otherwise~\cite{ThisSM}. The nonharmonic contribution to the action defines a characteristic momentum scale $p_k=[(k-1)!\hbar/|S_k|]^{1/k}$, at which the additional phase becomes of order unity. At $t_\caustic$, the leading-order displacement of a trajectory from the reference trajectory is $-\mqq_\caustic S_k\mom_\ini^{k-1}/(k-1)!$~\cite{ThisSM}. Evaluating its magnitude at $\mom_\ini=p_k$ yields the characteristic fringe size
\begin{align}
    \lnl = \frac{\hbar|\mqq_\caustic|}{p_k}.
\label{eq:lk}
\end{align}
The ratio $\lgau/\lnl=p_k/(2\zpmom)$ thus compares the characteristic momentum scale at which the nonharmonic contribution to the action becomes quantum mechanically significant with the momentum spread of the initial quantum state. Both length scales are proportional to $|\mqq_\caustic|$, so that the rescaling factor cancels from the dimensionless ratio that determines the shape of the interference pattern.

Figure~\ref{fig:overview} demonstrates the universality and quantitative predictive power of our results in four physically distinct scenarios, described in detail in the End Matter. The two folds arise from a cubic potential pulse and from continuous evolution in a static double-well potential, whereas the two cusps arise from the symmetric potentials governing matter-wave diffraction by a grating and the librational dynamics of a rotor. Despite the very different quantum dynamics leading to the first appearance of interference (left panels), the emerging interference patterns are remarkably similar within each family when expressed in units of $\lnl$ and $\taunl$ (middle panels). In all four scenarios, the universal expression in Eq.~\eqref{eq:universal} accurately reproduces the interference patterns obtained from the exact quantum dynamics. Crucially, the characteristic length scales entering this expression are calculated in closed form from classical trajectories (see End Matter), without fitting the quantum probability distributions. The two folds exhibit nearly identical interference patterns, consistent with their similar values of $\lgau/\lnl$. The two cusps exhibit similar first interference fringes despite their substantially different values of $\lgau/\lnl$, since in both cases the initial momentum spread is sufficient to populate the classical trajectories contributing to these fringes. The comparison with the corresponding classical dynamics (right panels) reveals the geometrical origin of the interference patterns: the fringes emerge on the side of the fold caustic reached by two classical trajectories and, after $t_\caustic$, within the region of the cusp reached by three classical trajectories. While the classical probability distributions exhibit peaks associated with the same caustics, they do not exhibit interference fringes. Thus, although the emerging interference patterns have no classical counterpart, their structure and characteristic scales are encoded in the classical dynamics.

\begin{figure*}[t]
  \centering
  \includegraphics[width=\textwidth]{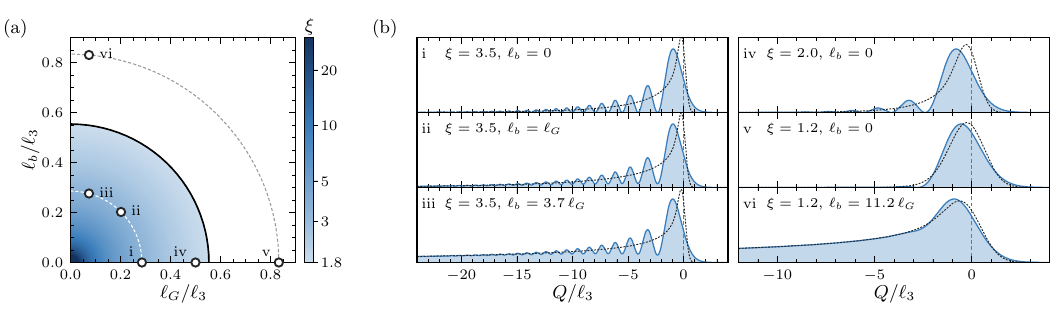}
\caption{Observability of quantum interference.
(a)~Coherence parameter $\xi$, Eq.~\eqref{eq:xi}, as a function of the refocused width $\lgau$ and the blurring length $\lblur$, both in units of $\ell_3$, for $\nbar=0$. The colored region corresponds to $\xi\geq1.8$ (black boundary), where at least one fringe beyond the main peak is visible.
(b)~Quantum probability distributions at $t_\caustic$ for the points (i)--(vi) in (a), each normalized to its maximum, together with the corresponding classical distributions on the same scale (dotted) and the position of the caustic (magenta dashed).
Left: interference patterns with equal $\xi=3.5$ (white dashed line in (a)), limited by the refocused width (i, $\lblur=0$), by both length scales (ii, $\lblur=\lgau$), or predominantly by blurring (iii, $\lblur=3.7\,\lgau$).
Right: interference close to the visibility threshold (iv, $\xi=2$, $\lblur=0$), and absence of visible fringes for equal $\xi=1.2$ (gray dashed line in (a)), either due to the large refocused width (v, $\lblur=0$) or predominantly due to decoherence (vi, $\lblur=11.2\,\lgau$).
The results are obtained from exact quantum simulations of the cubic pulse protocol in Fig.~\ref{fig:overview}(a), with $\heff=10^{-4}$, $\nbar=0$, and a white-noise force whose stochastic phase-space displacements during each free evolution are averaged exactly.}
  \label{fig:quantumness}
\end{figure*}

To account for decoherence and finite measurement resolution, we introduce a third characteristic length scale, the blurring length $\lblur$. We model decoherence by a white-noise force with momentum diffusion constant $D$. Within the linearized dynamics, a momentum kick $\delta\mom$ at time $t$ displaces the trajectories at $t_\caustic$ by $-A_\caustic\mqp(t)\delta\mom$. To leading order, decoherence thus stochastically shifts the interference pattern as a whole, with a variance defining the decoherence length
\begin{align}
\ldec^2=DA_\caustic^2\int_0^{t_\caustic}\dd t \,\mqp(t)^2.
\label{eq:ld}
\end{align}
The observed probability distribution is then given by $|\psi(\pos,t)|^2$, with $\psi(\pos,t)$ given by Eq.~\eqref{eq:universal}, convolved with a normalized Gaussian of variance $\lblur^2=\ldec^2+\lmeas^2$, where $\lmeas$ is the measurement resolution~\cite{ThisSM}. For an initial thermal state with mean occupation $\nbar$, the larger momentum spread populates more classical trajectories, while the larger position spread introduces additional blurring. Both effects are accounted for by replacing $\lgau^2$ with $\lgau^2/(2\nbar+1)$ in Eq.~\eqref{eq:universal} and increasing the variance of the Gaussian convolution to $\lblur^2+4\nbar(\nbar+1)\lgau^2/(2\nbar+1)$~\cite{ThisSM}. Thus, the three characteristic length scales, together with the initial thermal occupation, fully determine the observable interference pattern within this approximation.

The amount of observable quantum interference is governed by a single dimensionless combination of the three characteristic length scales, which we call the coherence parameter,
\begin{align}
\xi \equiv \frac{\lnl}{\sqrt{(2\nbar+1)\lgau^2+\lblur^2}}.
\label{eq:xi}
\end{align}
This parameter quantifies the range of coherence between classical trajectories: two trajectories interfere appreciably only if their initial momenta differ by less than approximately $\xi p_k$~\cite{ThisSM}. Equivalently, $\xi$ compares the characteristic fringe size with the width of the refocused probability distribution predicted by the thawed Gaussian approximation, including thermal occupation, decoherence, and finite measurement resolution. For a fold at $t_\caustic$, the interference fringes extend over a distance of order $\xi^2\ell_3$, their number scales as $\xi^3$, and the appearance of a fringe beyond the main peak requires $\xi\gtrsim1.8$~\cite{ThisSM}. As illustrated in Fig.~\ref{fig:quantumness}, interference patterns with the same $\xi$ exhibit fringes over a similar spatial range but with decreasing contrast as $\lblur$ increases (i–iii). For sufficiently small $\xi$, the fringes vanish (v and vi). The quantum probability distribution then deviates only weakly from its classical counterpart, and this deviation would have to be detected by other means, for instance, statistical discrimination~\cite{RieraCampeny2025}. Observing interference fringes thus requires the characteristic fringe size $\lnl$ to be sufficiently larger than each of $(2\nbar+1)^{1/2}\lgau$, $\ldec$, and $\lmeas$.

In summary, we have shown that the first appearance of quantum interference in the macroscopic quantum regime considered here is restricted to two families of universal patterns, irrespective of the details of the underlying nonharmonic potential. The universality originates from the geometry of the evolving Lagrangian manifold in the anisotropic semiclassical regime. Remarkably, the emerging quantum interference patterns and their sensitivity to decoherence can be quantitatively predicted from classical trajectories. The interplay of three characteristic length scales, together with the initial thermal occupation, determines the amount of observable quantum interference through a single dimensionless coherence parameter. Our results thus turn the prediction and optimization of the emerging quantum interference patterns into a problem largely governed by classical mechanics.

Although derived for one-dimensional dynamics, our results reveal a connection between the geometrical properties of classical dynamics and the emergence of macroscopic quantum interference that may extend well beyond the scenarios considered here. Given the inherent challenge of maintaining quantum coherence as the particle mass increases, we expect the universal interference patterns identified here to constitute some of the first observable signatures of quantum interference in increasingly unexplored regimes of macroscopic quantum physics.

\begin{acknowledgments}
We thank the Q-Xtreme synergy group for fruitful discussions. ARC thanks W. Kirkby, M. Aspelmeyer, N. Kiesel, M. Ciampini, and Y. Fein for helpful discussions. This research has been supported by the European Research Council (ERC) under the grant agreement No. 951234 (Q-Xtreme ERC-2020-SyG). The project that gave rise to these results received the support of a fellowship from the ``la Caixa'' Foundation (ID 100010434). The fellowship code is LCF/BQ/PR26/12130011.
\end{acknowledgments}

\bibliography{bibliography.bib}

\onecolumngrid   
\clearpage       
\twocolumngrid   

\section*{End Matter}

Here, we describe the protocols behind the four scenarios of Fig.~\ref{fig:overview} and compute the three length scales $\lgau$, $\lnl$, and $\ell_d$ for each of them. In each protocol, the particle is initialized in a sufficiently pure Gaussian state, modeled as the ground state of a harmonic potential of frequency $\trapfreq$ centered at $\pos_s$. At $t=0$, it starts evolving in a nonharmonic potential, either a short pulse between two free evolutions, as in Figs.~\ref{fig:overview}(a) and \ref{fig:overview}(c), or a static potential, as in Figs.~\ref{fig:overview}(b) and \ref{fig:overview}(d). The interference pattern is then observed in the position distribution around $t_\caustic$. All three lengths follow from the reference trajectory $\poscl(t)$ and the solution $\mqp(t)$ of Eq.~\eqref{eq:linear}. In general, this requires integrating Eq.~\eqref{eq:linear} numerically, but for pulses between free evolutions and for releases in static potentials, we find closed-form expressions. More details are given in the SM~\cite{ThisSM}.

\subsection*{Cubic pulse} 

The first protocol consists of a massive particle that evolves freely for a time $t_1$, during which its state expands, receives a short pulse of a potential $\pot_p(\pos)$ of duration $\tau$, and then evolves freely for a time $t_2$. The pulse has two roles. Its quadratic part refocuses the expanded state, while its nonharmonic part slightly deflects the trajectories, which then cross and interfere near the refocusing point. In Fig.~\ref{fig:overview}(a), we consider a cubic pulse, $\pot_p(\pos)=\mass\freq_p^2(\pos^2/2+\pos^3/\ell)$, which generates a fold. Such pulses could be implemented with optical potentials, as proposed for a levitated nanoparticle in Ref.~\cite{Neumeier2024} (see also Ref.~\cite{Rakhubovsky2021}). We now compute the three length scales that determine the interference pattern.
 
With $U(\pos)=\tau\pot_p(\pos)$, the pulse changes the momentum instantaneously by an amount $-U'(\pos)$. In Eq.~\eqref{eq:linear}, it thus suddenly changes  $\mass\dot y(t)$ by $-U''(\pos_s)y(t_1)$. Hence,
\begin{align}
  \mqp(t)=\begin{cases}t/\mass & 0\leq t<t_1,\\
  t/\mass-(t-t_1)t_1U''(\pos_s)/\mass^2 & t_1<t\leq t_1+t_2.
  \end{cases}
\label{eq:EM_B_pulse}
\end{align}
The state thus refocuses at $t_\caustic=t_1+t_2$ if $t_2$ is fixed by the condition $1/t_1+1/t_2=U''(\pos_s)/\mass$, and Eq.~\eqref{eq:lg} gives $A_\caustic=-t_2/t_1$. In Eq.~\eqref{eq:Sk}, the pulse contributes only at $t_1$, where $\mqp(t_1)=t_1/\mass$, so that $S_k=-(t_1/\mass)^kU^{(k)}(\pos_s)$. Hence, $\lgau=(t_2/t_1)\zppos$, and Eq.~\eqref{eq:lk} gives the fringe size
\begin{align}
  \lnl=\frac{t_2}{\mass}\left[\frac{\hbar^{k-1}|U^{(k)}(\pos_s)|}{(k-1)!}\right]^{1/k}.
  \label{eq:EM_pulse}
\end{align}
For the cubic pulse of Fig.~\ref{fig:overview}(a), $\pos_s=0$ and $U'''(0)=6U''(0)/\ell$, so that $k=3$. For $t_1=t_2=1/\freq$, $\lgau=\zppos$ and $\ell_3=(6\heff^2d/\ell)^{1/3}d$. The decoherence length follows from the same $\mqp(t)$. Equation~\eqref{eq:ld} gives
\begin{align}
  \ldec^2=\frac{Dt_2^2(t_1+t_2)}{3\mass^2}.
\label{eq:EM_ld_pulse}
\end{align}
For $t_1=t_2=1/\freq$, as in Figs.~\ref{fig:overview}(a) and \ref{fig:quantumness}, the decoherence length simplifies to $\ldec^2=2D/(3\mass^2\freq^3)$.

\subsection*{Double well} 

The second protocol consists of a massive particle released from rest at $\pos_s$, close to the barrier top of a static double-well potential $\pot(\pos)=(\mass\freq^2/2)[-\pos^2+\pos^4/(2d^2)]$ in Fig.~\ref{fig:overview}(b). Near the barrier top, the potential is approximately an inverted harmonic oscillator, which accelerates the expansion of the state. The particle then rolls down into the well, and the state refocuses at the opposite, outer turning point $\pos_r$ of the reference trajectory. There, trajectories launched with different momenta cross and interfere, generating a fold. A release of this type has been proposed in Ref.~\cite{RodaLlordes2024} to prepare macroscopic quantum superpositions of a levitated nanoparticle. In an inverted potential, the accelerated expansion of the motional state of a levitated nanoparticle has recently been demonstrated~\cite{Duchan2025, Tomassi2026}, and the quantum physics of the inverted harmonic oscillator has been probed experimentally with a Bose--Einstein condensate~\cite{Ji2026}. Classical non-Gaussian states generated by the nonlinear motion of a levitated nanoparticle have also been observed~\cite{Muffato2025}. We now compute the three length scales, first for a general static potential and then for the double well.

For a release from rest at $\pos_s$ in a static potential $\pot(\pos)$, differentiating the equation of motion $\mass\ddot{\poscl}(t)=-\pot'(\poscl(t))$ in time shows that the velocity of the reference trajectory solves Eq.~\eqref{eq:linear}, with $\dot\poscl(0)=0$ and $\mass\ddot\poscl(0)=-\pot'(\pos_s)$. Matching the initial conditions of $\mqp(t)$, we obtain
\begin{align}
  \mqp(t)=-\frac{\bar\mom(t)}{\mass\pot'(\pos_s)},
  \label{eq:EM_turning}
\end{align}
where $\bar\mom(t)$ is the momentum of the reference trajectory. Since $\mqp(t)$ is proportional to $\bar\mom(t)$, it vanishes when the reference trajectory comes to rest. The state thus refocuses at the next turning point $\pos_r$ of the reference trajectory, reached at $t_\caustic$, and Eq.~\eqref{eq:lg} gives $A_\caustic=\pot'(\pos_s)/\pot'(\pos_r)$. To evaluate Eq.~\eqref{eq:Sk}, we change the integration variable from $t$ to $\pos=\poscl(t)$, with $\bar\mom\,\dd t=\mass\,\dd\pos$ and $\bar\mom(\pos)^2=2\mass[E_0-\pot(\pos)]$, where $E_0=\pot(\pos_s)$. Since $E_0-\pot(\pos)$ vanishes at both turning points, two integrations by parts give
\begin{align}
  S_3=\frac{\pot'(\pos_r)^2-\pot'(\pos_s)^2}{\mass\pot'(\pos_s)^3}.
  \label{eq:EM_S3}
\end{align}

For the double well potential defined above, and with $0<\pos_s<d$, the reference trajectory turns at $\pos_r=(2d^2-\pos_s^2)^{1/2}$. Hence, $A_\caustic=-\pos_s/\pos_r$, and Eq.~\eqref{eq:EM_S3} gives $S_3=-2d^2/(\mass^2\freq^2\pos_s^3)$. The refocused width is thus $\lgau=(\pos_s/\pos_r)\zppos$, and Eq.~\eqref{eq:lk} gives the fringe size
\begin{align}
  \ell_3=\heff^{2/3}\frac{d^2}{\pos_r}.
\end{align}
Substituting Eq.~\eqref{eq:EM_turning} into Eq.~\eqref{eq:ld} and changing the integration variable from $t$ to $\pos=\poscl(t)$, as above, gives $\ldec^2=DJ(E_0)/[\mass\pot'(\pos_r)^2]$, where $J(E_0)=\int_{\pos_s}^{\pos_r}\dd\pos\,\bar\mom(\pos)$ is the abbreviated action of the reference trajectory between its turning points. Explicit expressions for $t_\caustic$ and $J(E_0)$ are given in the SM~\cite{ThisSM}.

\subsection*{Grating} 

The third protocol consists of a massive particle that evolves freely, receives a short pulse of a standing-wave potential, $\pot_p(\pos)=-V_0\cos(\pos/d)$ in Fig.~\ref{fig:overview}(c), and evolves freely again. During the first free evolution, the state expands over several wells of the grating. The harmonic part of each well then locally refocuses the part of the state that reaches it, while its nonharmonic part deflects the trajectories, which cross and interfere near the refocusing point. Since each well is symmetric about its minimum, each generates a cusp. Long after the refocusing, the patterns of neighboring wells overlap and interfere, which underlies the Talbot effect of near-field interferometry~\cite{Berry1999, Hornberger2012}. A protocol of this type has been proposed for a levitated nanoparticle in Ref.~\cite{Bateman2014}, and optical gratings are well established in molecular matter-wave interferometry~\cite{Hornberger2012, Fein2019, Pedalino2026}. We now compute the three length scales for the cusp of the central well.

The particle starts at the minimum of the central well, $\pos_s=0$. Since the force vanishes there, the reference trajectory remains at $\pos=0$ throughout the protocol. The calculation is analogous to that for the cubic pulse. In particular, $\mqp(t)$ is given by Eq.~\eqref{eq:EM_B_pulse}, and we only need the derivatives of $U(\pos)=\tau\pot_p(\pos)$ at the minimum. The second derivative, $U''(0)=\tau V_0/d^2$, sets the refocusing. The third derivative vanishes by symmetry, $U'''(0)=0$, so that $S_3=0$. The leading nonharmonic contribution is therefore quartic, with $U''''(0)=-U''(0)/d^2$, and $k=4$. Equation~\eqref{eq:Sk} still holds in this case, since $\partial^3\pot/\partial\pos^3$ vanishes along the reference trajectory. As for the cubic pulse, the pulse contributes to Eq.~\eqref{eq:Sk} only at $t_1$, which gives $S_4=(t_1/\mass)^4U''(0)/d^2$. Inserting this into Eq.~\eqref{eq:EM_pulse}, we obtain the fringe size
\begin{align}
  \ell_4=\frac{t_2}{\mass}\left[\frac{\hbar^3U''(0)}{6d^2}\right]^{1/4},
\end{align}
where $U''(0)/\mass=1/t_1+1/t_2$ is fixed by the refocusing condition. For equal free evolutions, $t_1=t_2=1/\freq$, the refocused width is $\lgau=\zppos$, and the fringe size reduces to $\ell_4=(\heff^3/3)^{1/4}d$. Finally, since $\mqp(t)$ in Eq.~\eqref{eq:EM_B_pulse} depends on the pulse only through $U''(\pos_s)$, the decoherence length is again given by Eq.~\eqref{eq:EM_ld_pulse}, and $\ldec^2=2D/(3\mass^2\freq^3)$ for $t_1=t_2=1/\freq$.

Note that the Taylor expansion of $U(\pos)$ needs to hold only for the trajectories that form the pattern, not for the whole state. In Fig.~\ref{fig:overview}(c), the state reaches the pulse with a width $t_1\zpmom/\mass\approx5d$ and thus covers several wells. The trajectory that reaches the minimum at $2\pi nd$, with integer $n$, is not deflected by the pulse and arrives at $2\pi nd(1+t_2/t_1)$ at $t_\caustic$. The cusps of neighboring wells are thus separated by $2\pi d(1+t_2/t_1)$, and the boxed region of Fig.~\ref{fig:overview}(c) shows the one of the central well.

\subsection*{Libration}

The fourth protocol consists of a rotor with moment of inertia $I$ in a linearly polarized optical tweezer, which librates in the alignment potential $\pot(\theta)=(I\freq^2/2)\sin^2\theta$ in Fig.~\ref{fig:overview}(d), where $\theta$ is the angle between the rotor axis and the polarization~\cite{Kuhn2017}. The rotor starts at the minimum, $\theta_s=0$, and its state first expands and then refocuses after half a libration period, as for a harmonic potential. The nonharmonic part of the potential deflects the angular trajectories, which cross and interfere near the refocusing point. Since the potential is symmetric about its minimum, this generates a cusp. Librations of levitated nanoparticles have been cooled to the quantum ground state~\cite{Dania2025, Troyer2026} and squeezed below the vacuum fluctuations with an optically generated inverted potential~\cite{SchmittKremer2026}; see also Ref.~\cite{Stickler2018} for a proposal based on orientational quantum revivals. We now compute the three length scales.

The results of the main text apply with $\theta$ in place of $\pos$, $I$ in place of $\mass$, and $d=1\,$rad, so that $\heff=\hbar/(I\freq)$ and $\theta_\mathrm{zp}=[\hbar/(2I\trapfreq)]^{1/2}$. Since the torque vanishes at $\theta_s=0$, the reference trajectory remains at the minimum, $\bar\theta(t)=0$. Equation~\eqref{eq:linear} then describes a harmonic oscillator with $\pot''(0)=I\freq^2$, and its solution with the initial conditions of $\mqp(t)$ is
\begin{align}
  \mqp(t)=\frac{\sin(\freq t)}{I\freq}.
\end{align}
It first vanishes at $t_\caustic=\pi/\freq$. At this time, Eq.~\eqref{eq:lg} gives $A_\caustic=-1$, so that the refocused width equals the initial one, $\lgau=\theta_\mathrm{zp}$.

For the fringe size, we need the leading nonharmonic derivative of the potential at the minimum. Since $\pot(\theta)$ is even in $\theta$, $\pot'''(0)=0$, so that $S_3=0$ and $k=4$. Equation~\eqref{eq:Sk} holds in this case, since $\partial^3\pot/\partial\theta^3$ vanishes along the reference trajectory. Writing $\pot(\theta)=(I\freq^2/4)(1-\cos2\theta)$, we find $\pot''''(0)=-4I\freq^2$. Since the reference trajectory remains at $\theta=0$, Eq.~\eqref{eq:Sk} reduces to an integral of $\mqp(t)^4$,
\begin{align}
  S_4=\frac{4}{I^3\freq^2}\int_0^{\pi/\freq}\dd t\,\sin^4(\freq t)=\frac{3\pi}{2I^3\freq^3}.
\end{align}
Inserting this into Eq.~\eqref{eq:lk}, we obtain the fringe size
\begin{align}
  \ell_4=\left(\frac{\pi}{4}\right)^{1/4}\heff^{3/4},
\end{align}
in radians, with the corresponding time scale $\tau_4=I\ell_4^2/\hbar$.

Finally, for a torque noise of strength $D$, the decoherence length follows from Eq.~\eqref{eq:ld} with $A_\caustic^2=1$ and $\int_0^{t_\caustic}\dd t\,\mqp(t)^2=\pi/(2I^2\freq^3)$, which gives $\ldec^2=\pi D/(2I^2\freq^3)$. A release away from the minimum, $\theta_s\neq0$, is instead a turning-point protocol, as for the double well, with $A_\caustic=-1$ by symmetry~\cite{ThisSM}.
\end{document}


\title{Supplemental Material:\\
Universal emergence of quantum interference patterns of massive particles}

\author{Andreu Riera-Campeny \orcid{0000-0003-3260-993X}}
\affiliation{ICFO – Institut de Ciencies Fotoniques, The Barcelona Institute of Science and Technology, Castelldefels, Barcelona 08860, Spain}

\author{Patrick Maurer \orcid{0000-0002-0423-8898}}
\affiliation{Institute for Quantum Optics and Quantum Information of the Austrian Academy of Sciences, 6020 Innsbruck, Austria}

\author{Oriol Romero-Isart \orcid{0000-0003-4006-3391}}
\affiliation{ICFO – Institut de Ciencies Fotoniques, The Barcelona Institute of Science and Technology, Castelldefels, Barcelona 08860, Spain}
\affiliation{ICREA – Institucio Catalana de Recerca i Estudis Avançats, Barcelona 08010, Spain}

\date{\today}

\maketitle

\setcounter{figure}{0}
\setcounter{equation}{0}
\renewcommand{\thefigure}{S\arabic{figure}}
\renewcommand{\theequation}{S\arabic{equation}}
\renewcommand{\bibnumfmt}[1]{[S#1]}
\renewcommand{\citenumfont}[1]{S#1}
\setcounter{section}{0}
\renewcommand\thesection{S\arabic{section}}

This Supplemental Material derives the results quoted in the main text. Equations and figures without the prefix S refer to the main text. 
Section~\ref{sec:S_universal} derives the universal patterns, Eq.~\eqref{eq:universal}, and the classical quantities that enter them. Section~\ref{sec:S_noise} adds thermal initial states, noise, and measurement. Section~\ref{sec:S_classical} compares the patterns with those of a classical ensemble. Section~\ref{sec:S_airy} characterizes the fringes of the Airy pattern. Section~\ref{sec:S_protocols} gives the classical data of the protocols of Fig.~\ref{fig:overview}, in closed form where possible. Table~\ref{tab:S_scales} collects the quantities that fix the pattern.

\begin{table}[h]
  \caption{Quantities that fix the pattern near the refocusing time. The first three, and the integral in $\ldec$, are classical and follow from the reference trajectory. The others combine them with the zero-point scales $\zppos$ and $\zpmom$, the thermal occupation $\nbar$, the momentum diffusion constant $D$, and the resolution $\lmeas$.}
  \label{tab:S_scales}
  \begin{ruledtabular}
  \begin{tabular}{ll}
  Quantity & Definition\\
  \colrule
  Refocusing time & $t_\caustic\text{  with  }\mqp(t_\caustic)=0$\\
  Rescaling factor & $\mqq_\caustic=\mqq(t_\caustic)$\\
  Action coefficient & $S_k$, Eqs.~\eqref{eq:S_S3} and \eqref{eq:S_S4}\\
  Momentum scale & $p_k=[(k-1)!\hbar/|S_k|]^{1/k}$\\
  Fringe size & $\lnl=\hbar|\mqq_\caustic|/p_k$\\
  Fringe time & $\taunl=\mass\lnl^2/\hbar$\\
  Refocused width & $\lgau=|\mqq_\caustic|\zppos$\\
  Decoherence length & $\ldec^2=D\mqq_\caustic^2\int_0^{t_\caustic}\dd t\,\mqp(t)^2$\\
  Blurring length & $\lblur^2=\ldec^2+\lmeas^2$\\
  Thermal blur & $\ell_\mathrm{th}^2=4\nbar(\nbar+1)\lgau^2/(2\nbar+1)$\\
  Inverse width of the populations $\rho(s,s)$& $\zeta^2=\lgau^2/[(2\nbar+1)\lnl^2]$\\
  Coherence parameter & $\xi^{-2}=[(2\nbar+1)\lgau^2+\lblur^2]/\lnl^2$\\
  \end{tabular}
  \end{ruledtabular}
\end{table}

\section{Universal interference patterns}\label{sec:S_universal}

Here, we derive Eq.~\eqref{eq:universal}, together with the action coefficient, Eq.~\eqref{eq:Sk}, and the fringe size, Eq.~\eqref{eq:lk}. We first write the semiclassical wave function as an integral over the initial momentum. We then approximate its phase and its amplitude near a refocusing time.

\textit{Semiclassical regime.}---In units of $d$, $1/\freq$, and $\mass\freq d$, $\hbar$ enters the dynamics only through $\heff$, Eq.~\eqref{eq:heff}. The zero-point scales of the initial state, $\zppos/d=[\heff\freq/(2\trapfreq)]^{1/2}$ and $\zpmom/(\mass\freq d)=[\heff\trapfreq/(2\freq)]^{1/2}$, are both small compared with the classical scales provided $\heff \ll \trapfreq/\freq \ll 1/\heff$. For a silica sphere of radius $50\,$nm ($\mass=1.15\times10^{-18}\,$kg) in a nonharmonic electrostatic potential with $\freq/2\pi=10\,$kHz~\cite{Tomassi2026} and $d=1\,\mu$m, $\heff=1.5\times10^{-9}$. For the nanorotor of Ref.~\cite{Troyer2026} (moment of inertia $I=6\times10^{-32}\,$kg\,m$^2$), librating at $\freq/2\pi=1\,$MHz with $d=1\,$rad, $\heff=2.8\times10^{-10}$.

\textit{Semiclassical propagation.}---We write the propagator in the mixed position--momentum representation, which, unlike the position representation, remains regular at the refocusing times. With $\langle\pos|\mom_\ini\rangle=\exp(i\pos\mom_\ini/\hbar)/(2\pi\hbar)^{1/2}$, we write $\psi(\pos,t) = \int\dd\mom_\ini \langle\pos|\Uop(t)|\mom_\ini\rangle\tilde\psi_\ini(\mom_\ini)$ and use the semiclassical propagator~\cite{Berry1972, Littlejohn1986, Heller2018}
\begin{align}
  \langle\pos|\Uop(t)|\mom_\ini\rangle\simeq\left|\frac{1}{2\pi\hbar}\frac{\partial^2\action}{\partial\pos\partial\mom_\ini}(\pos,t;\mom_\ini)\right|^{1/2}\exp\left[\frac{i}{\hbar}\action(\pos,t;\mom_\ini)\right].
  \label{eq:S_propagator}
\end{align}
Here, the mixed action $\action(\pos,t;\mom_\ini)$ is the generating function of the classical flow for the trajectory launched with momentum $\mom_\ini$ that reaches $\pos$ at time $t$. Its derivatives give the final momentum and the initial position of this trajectory, $\partial\action(\pos,t;\mom_\ini)/\partial\pos = \mom(\pos,t;\mom_\ini)$ and $\partial\action(\pos,t;\mom_\ini)/\partial\mom_\ini = \pos_\ini(\pos,t;\mom_\ini)$. Hence, $\partial^2\action(\pos,t;\mom_\ini)/(\partial\pos\partial \mom_\ini) = \partial\pos_\ini(\pos,t;\mom_\ini)/\partial\pos$, the inverse of the stability element $\partial\pos/\partial\pos_\ini$ of this trajectory at fixed $\mom_\ini$. Equation~\eqref{eq:S_propagator} holds where $\partial\pos/\partial\pos_\ini\neq0$, up to a Maslov phase that depends only on the number of zeros of $\partial\pos(t')/\partial\pos_\ini$ along the trajectory, $0<t'<t$~\cite{Maslov1981,Littlejohn1992}. We show below that this phase is the same for all trajectories that form the pattern, so we can drop it as a global phase. Inserting $\tilde\psi_\ini(\mom_\ini) = \amplitude_\ini(\mom_\ini)\exp[i\action_\ini(\mom_\ini)/\hbar]$ gives the semiclassical wave function
\begin{align}
  \psi(\pos,t) \simeq \int\dd\mom_\ini\,\totamp(\pos,t;\mom_\ini)\,e^{i\totact(\pos,t;\mom_\ini)/\hbar},
  \label{eq:S_semiclassical}
\end{align}
with the amplitude $\totamp(\pos,t;\mom_\ini)=\amplitude_\ini(\mom_\ini)\,|\partial\pos_\ini/\partial\pos|^{1/2}/(2\pi\hbar)^{1/2}$ and the phase $\totact(\pos,t;\mom_\ini)=\action(\pos,t;\mom_\ini)+\action_\ini(\mom_\ini)$. Since $\mqq_\caustic\neq0$, see Eq.~\eqref{eq:S_wronskian} below, Eq.~\eqref{eq:S_semiclassical} is regular at $t_\caustic$. For the ground state centered at $(\pos_s,0)$ we have the initial action $\action_\ini(\mom_\ini) =-\pos_s\mom_\ini$, and the stationary-phase condition reads
\begin{align}
    \label{eq:S_spa}
    \frac{\partial \totact}{\partial \mom_\ini}(\pos,t;\mom_\ini) = \pos_\ini(\pos,t;\mom_\ini) - \pos_s = 0 .
\end{align}
The stationary points are therefore the trajectories launched from $\pos_\ini=\pos_s$, i.e., from the Lagrangian manifold of the initial state~\cite{Maslov1981, Littlejohn1992}.

\begin{figure}[h]
  \centering
  \includegraphics[width=\columnwidth]{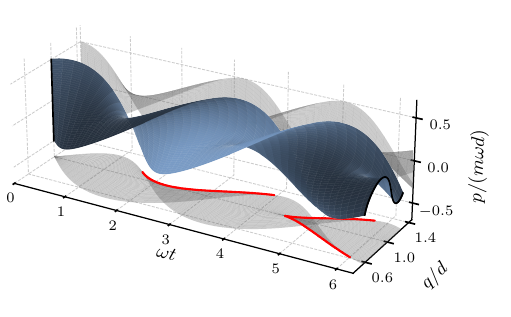}
  \caption{Lagrangian manifold of the double well $\pot=(\mass\freq^2/2)(-\pos^2+\pos^4/2d^2)$ for a release at the bottom of the right well, $\pos_s=d$, with initial momenta $|\mom_\ini|\leq0.5 \mass\freq d$, swept by $\lagman_t$ for $0\leq\freq t\leq2\pi$ (blue). Black lines: initial $\lagman_t$ at $t=0$ and final $\lagman_t$ at $\omega t=2\pi$. Red: points where $\lagman_t$ has a vertical tangent, and their projection onto the $(t,\pos)$ plane, the caustics. Gray: projections of the manifold onto the $(t,\pos)$ and $(t,\mom)$ planes.}
  \label{fig:lagrangian}
\end{figure}

\textit{Lagrangian manifold.}---In the anisotropic semiclassical regime, the initial state is concentrated on the vertical line $\lagman_0=\{(\pos_s,\mom_\ini)\}$ of phase space, and it is coherent along it. The classical flow transports this line into the curve $\lagman_t = \{(\poscl(t;\mom_\ini), \bar\mom(t;\mom_\ini))\}$, where $\poscl(t;\mom_\ini)$ and $\bar\mom(t;\mom_\ini)$ are the position and momentum at time $t$ of the trajectory launched from $(\pos_s,\mom_\ini)$. As $t$ varies, $\lagman_t$ sweeps a surface in the space $(t,\pos,\mom)$, shown in Fig.~\ref{fig:lagrangian}. The classical trajectories organizing quantum dynamics are the intersections of $\lagman_t$ with the vertical line through $\pos$, i.e., the trajectories that reach $\pos$ at time $t$.

In the Gaussian approximation, $\lagman_t$ is a straight line. It rotates and becomes vertical at $t_\caustic$, when all trajectories reach the same position. The nonharmonic potential bends $\lagman_t$, so that it becomes vertical only at isolated points. There, the projection of the surface onto the $(\pos,t)$ plane folds, and the projected fold lines in the $(\pos,t)$ plane are the caustics. The shape of the bending sets the type of caustic. A bending quadratic in $\mom_\ini$, which corresponds to $S_3\neq0$, gives a fold. On one side of a fold, two trajectories reach each position, and on the other side none does. When the quadratic bending vanishes, the cubic one gives a cusp. It consists of two fold lines that meet at $t_\caustic$, and three trajectories reach each position between them. Figure~\ref{fig:lagrangian} shows both cases for a release at the bottom of the right well, which is asymmetric. There, the trajectories refocus after each half-period of the small oscillations, $\pi/(\sqrt{2}\freq)$. They form a fold at odd half-periods and a cusp at even ones, because the quadratic bending accumulated over a full period cancels.

\textit{Phase approximation.}---Let $\poscl(t;\mom_\ini)$ be the position at time $t$ of the trajectory launched from $(\pos_s,\mom_\ini)$, and $\mqq(t;\mom_\ini)$ its derivative with respect to the initial position. The reference trajectory is $\poscl(t)=\poscl(t;0)$, with $\mqq(t)=\mqq(t;0)$ and $\mqp(t)=\partial\poscl(t;0)/\partial \mom_\ini$. The starting point is an exact identity. Integrating Eq.~\eqref{eq:S_spa} over $\mom_\ini$ gives
\begin{align}
  \Delta \totact(\pos,t;\mom_\ini) =\int_0^{\mom_\ini}\dd\mom'\,[\pos_\ini(\pos,t;\mom')-\pos_s],
  \label{eq:S_phase_exact}
\end{align}
where $\Delta\totact(\pos,t;\mom_\ini)\equiv \totact(\pos,t;\mom_\ini)-\totact(\pos,t;0)$. The integrand follows from the landing map at fixed $\mom'$. The trajectory launched from $(\pos_\ini,\mom')$ reaches the position
\begin{align}
  \pos=\poscl(t;\mom')+\mqq(t;\mom')(\pos_\ini-\pos_s)+O[(\pos_\ini-\pos_s)^2].
  \label{eq:S_landing}
\end{align}
Dropping the quadratic remainder and replacing $\mqq(t;\mom')$ by $\mqq(t)$, two approximations whose errors we estimate below, we obtain
\begin{align}
  \pos_\ini(\pos,t;\mom')-\pos_s\simeq\frac{\pos-\poscl(t;\mom')}{\mqq(t)}.
  \label{eq:S_inversion}
\end{align}
Next, we expand the landing positions of the trajectories launched from $\pos_s$ as
\begin{align}
  \poscl(t;\mom_\ini) = \poscl(t)+\mqp(t)\mom_\ini+\sum_{n\geq2}X_n(t)\frac{\mom_\ini^n}{n!},
  \label{eq:S_raymap}
\end{align}
with $X_n(t)=\partial^n \poscl(t;0)/\partial \mom_\ini^n$. Inserting Eq.~\eqref{eq:S_raymap} into Eq.~\eqref{eq:S_inversion} and integrating Eq.~\eqref{eq:S_phase_exact} term by term, with $Q=\pos-\poscl(t)$, gives
\begin{align}
  \Delta \totact(\pos,t;\mom_\ini)\simeq &\frac{Q\mom_\ini}{\mqq(t)}-\frac{\mqp(t)\mom_\ini^2}{2\mqq(t)}-\sum_{n\geq3}\frac{X_{n-1}(t)}{\mqq(t)}\frac{\mom_\ini^n}{n!}.
  \label{eq:S_phase_t}
\end{align}

\textit{Classical coefficients.}---All coefficients of Eq.~\eqref{eq:S_phase_t} follow from the reference trajectory. With $\pot^{(n)}(t)\equiv\partial_\pos^n\pot(\poscl(t),t)$, the first derivatives of a trajectory with respect to its initial conditions, evaluated on the reference trajectory, obey the linearized equation
\begin{align}
  \mass\ddot y(t)=-\pot^{(2)}(t)\,y(t).
  \label{eq:S_linear}
\end{align}
The stability elements $\mqq(t)$ and $\mqp(t)$ are its solutions with $[y(0),\mass\dot y(0)]=(1,0)$ and $(0,1)$, respectively. Their Wronskian is conserved,
\begin{align}
  \mass[\mqq(t)\dot\mqp(t)-\dot\mqq(t)\mqp(t)]=1.
  \label{eq:S_wronskian}
\end{align}
At the refocusing time, $\mqp(t_\caustic)=0$, so that $\mqq_\caustic=1/[\mass\dot\mqp(t_\caustic)]$ and, close to $t_\caustic$, $\mqp(t)\simeq(t-t_\caustic)/(\mass\mqq_\caustic)$. The solution of Eq.~\eqref{eq:S_linear} with zero position and unit momentum at time $t'$,
\begin{align}
  R(t,t')=\mqp(t)\mqq(t')-\mqq(t)\mqp(t'),
  \label{eq:S_R}
\end{align}
is the response of the position at $t$ to a unit impulse at $t'$. At the refocusing time, it reduces to $R(t_\caustic,t')=-\mqq_\caustic\mqp(t')$. A momentum kick $\delta\mom$ at time $t'$ thus displaces the trajectory at $t_\caustic$ by $-\mqq_\caustic\mqp(t')\delta\mom$.

The nonlinear coefficients follow in the same way. Differentiating the equation of motion $n\geq2$ times with respect to $\mom_\ini$ at $\mom_\ini=0$ gives
\begin{align}
  \mass\ddot{X}_n(t)=-\pot^{(2)}(t)X_n(t)-F_n(t),
  \label{eq:S_Xn_eom}
\end{align}
with $X_n(0)=\dot X_n(0)=0$. The source $F_n(t)$ collects the terms with $\pot^{(m)}(t)$, $m\geq3$, and involves only $\mqp(t)$ and $X_j(t)$ with $j<n$. For instance, $F_2(t)=\pot^{(3)}(t)\mqp(t)^2$ and $F_3(t)=\pot^{(4)}(t)\mqp(t)^3+3\pot^{(3)}(t)\mqp(t) X_2(t)$. Equation~\eqref{eq:S_Xn_eom} is Eq.~\eqref{eq:S_linear} driven by the force $-F_n(t)$, so that
\begin{align}
  X_n(t)=-\int_0^t\dd t'\,R(t,t')F_n(t').
  \label{eq:S_Xn}
\end{align}

\textit{Universal phase.}---Close to a refocusing time, $\mqp(t)\simeq\Delta t/(\mass\mqq_\caustic)$ and $\mqq(t)\simeq\mqq_\caustic$, with $\Delta t=t-t_\caustic$. The quadratic term of Eq.~\eqref{eq:S_phase_t} then vanishes linearly in $\Delta t$ and competes with the first term of the sum that does not vanish at $t_\caustic$. Let it be the one with $n=k$, and define the action coefficient
\begin{align}
  S_k=-\frac{X_{k-1}(t_\caustic)}{\mqq_\caustic}.
  \label{eq:S_Sk_X}
\end{align}
Retaining the linear, quadratic, and $k$th-order terms, Eq.~\eqref{eq:S_phase_t} becomes
\begin{align}
  \Delta\totact(\pos,t;\mom_\ini) \simeq \frac{Q\mom_\ini}{\mqq_\caustic}-\frac{\Delta t \mom_\ini^2}{2\mass\mqq_\caustic^2}+\frac{S_k}{k!}\mom_\ini^k,
  \label{eq:S_phase}
\end{align}
where the first two terms describe the harmonic refocusing and the last one is the extra action from the nonharmonic potential. By Eqs.~\eqref{eq:S_raymap} and \eqref{eq:S_Sk_X}, the trajectory launched with momentum $\mom_\ini$ reaches $\poscl(t_\caustic;\mom_\ini)=\poscl(t_\caustic)-\mqq_\caustic S_k\mom_\ini^{k-1}/(k-1)!$ at $t_\caustic$, to lowest order in $\mom_\ini$. This is the deflection quoted in the main text. The action coefficients follow from Eq.~\eqref{eq:S_Xn} with $R(t_\caustic,t')=-\mqq_\caustic\mqp(t')$. For $k=3$, the source $F_2(t)$ gives
\begin{align}
  S_3=-\int_0^{t_\caustic}\dd t\,\pot^{(3)}(t)\mqp(t)^3,
  \label{eq:S_S3}
\end{align}
which is Eq.~\eqref{eq:Sk}. For $k=4$, the source $F_3(t)$ gives
\begin{align}
  S_4=-\int_0^{t_\caustic}\dd t\left[\pot^{(4)}(t)\mqp(t)^4+3\pot^{(3)}(t)\mqp(t)^2X_2(t)\right].
  \label{eq:S_S4}
\end{align}
The second term is absent when $\pot^{(3)}(t)$ vanishes along the reference trajectory. 

In terms of the momentum scale $p_k=[(k-1)!\hbar/|S_k|]^{1/k}$, at which the extra action reaches $\hbar/k$, Eq.~\eqref{eq:S_phase} reads
\begin{align}
  \frac{\Delta \totact(\pos,t;\mom_\ini)}{\hbar}\simeq&\operatorname{sgn}(\mqq_\caustic)\frac{Q}{\lnl} \frac{\mom_\ini}{\mom_k}-\frac{\Delta t}{2\taunl}\left(\frac{\mom_\ini}{\mom_k}\right)^2\nonumber\\
  &+\frac{\operatorname{sgn}(S_k)}{k}\left(\frac{\mom_\ini}{p_k}\right)^k,
  \label{eq:S_phase_s}
\end{align}
with the fringe size $\lnl=\hbar|\mqq_\caustic|/p_k$, Eq.~\eqref{eq:lk}, and the fringe time $\taunl=\mass\lnl^2/\hbar$. We write $\ell_3$ and $\tau_3$ for the fold, and $\ell_4$ and $\tau_4$ for the cusp. The pattern thus varies on the length scale $\lnl$ and the time scale $\taunl$. Since $\mqq_\caustic$ and $S_k$ are classical, $\lnl$, $\taunl$, and $p_k$ are small compared with $d$, $1/\freq$, and $\mass\freq d$, respectively, in the semiclassical limit. The last ratio defines the small parameter
\begin{align}
  \epsilon=\frac{p_k}{\mass\freq d}\propto\heff^{1/k},
  \label{eq:S_eps}
\end{align}
in terms of which $\lnl/d\propto\epsilon^{k-1}$, $\freq\taunl\propto\epsilon^{k-2}$, and $\heff\propto\epsilon^k$. In optics, these are the fringe exponents of the corresponding diffraction catastrophes~\cite{BerryUpstill1980, Berry1977_2}. The pattern therefore forms in the region (i)~$\mom_\ini/\mass\freq d=O(\epsilon)$, (ii)~$Q/d=O(\epsilon^{k-1})$, and (iii)~$\freq\Delta t=O(\epsilon^{k-2})$, to which we restrict hereafter. In this region, the retained terms of Eq.~\eqref{eq:S_phase} are $O(\epsilon^k)$, like $\hbar$, whereas every term neglected in Eqs.~\eqref{eq:S_inversion} and \eqref{eq:S_phase} carries an additional factor $\mom_\ini/(\mass \freq d)=O(\epsilon)$, $\freq \Delta t=O(\epsilon^{k-2})$, or $(\pos_\ini-\pos_s)/d=O(\epsilon^{k-1})$. Equation~\eqref{eq:S_phase} thus gives $\Delta\totact(\pos,t;\mom_\ini)/\hbar$ close to the caustic up to an error $O(\epsilon)$.

\textit{Amplitude approximation.}---The amplitude of Eq.~\eqref{eq:S_semiclassical} involves $\partial\pos/\partial\pos_\ini$ for the trajectory launched with momentum $\mom_\ini$ that reaches $\pos$. Within the region (i)--(iii), this trajectory differs from the reference trajectory at $t_\caustic$ by terms of order $\epsilon$, so that $\partial\pos/\partial\pos_\ini=\mqq_\caustic[1+O(\epsilon)]$ and
\begin{align}
  \totamp(\pos,t;\mom_\ini) = \frac{\amplitude_\ini(\mom_\ini)}{(2\pi\hbar|\mqq_\caustic|)^{1/2}}\,[1+O(\epsilon)].
  \label{eq:S_amplitude}
\end{align}
In particular, $\partial\pos/\partial\pos_\ini$ does not vanish at time $t$ for any of these trajectories. Since $\partial\pos(t')/\partial\pos_\ini$ solves the linearized equation of motion along the trajectory and equals $1$ at $t'=0$, its zeros are simple and move continuously with $\mom_\ini$, and they can enter or leave the interval $0<t'<t$ only through $t'=t$. All trajectories in the region (i)--(iii) thus have the same number of zeros and the same Maslov phase, which we drop as a global phase. At later times, or far from the reference trajectory, the Maslov phases can differ and must be kept. Together, Eqs.~\eqref{eq:S_phase} and \eqref{eq:S_amplitude} give $\psi(\pos,t)$ up to a relative error $O(\epsilon)\propto\heff^{1/k}$.

\begin{figure*}
  \centering
  \includegraphics[width=\textwidth]{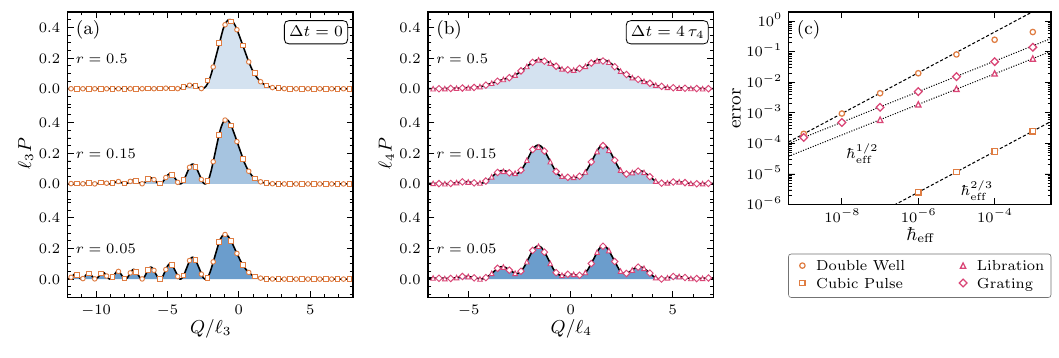}
  \caption{Universality of the interference patterns, for the protocols of Fig.~\ref{fig:overview}. (a)~Exact distributions at $t_\caustic$ for the two fold protocols, the double well (circles) and the cubic pulse (squares), and the Gaussian--Airy function, Eq.~\eqref{eq:S_GA} (line), for $r\equiv (\lgau/\lnl)^2 = 0.5$, $0.15$, and $0.05$, at $\heff=10^{-9}$. (b)~Same for the two cusp protocols, libration about the potential minimum, $\theta_s=0$ (triangles), and the grating (diamonds), and the Gaussian--Pearcey function, Eq.~\eqref{eq:S_GP}, at $\Delta t=4\tau_4$ and $\heff=10^{-6}$. For each $r$, the trap frequency $\trapfreq$ is chosen to give it. (c)~Error of the universal patterns: total variation distance between the exact position distribution and the universal pattern of Eq.~\eqref{eq:universal}, over $-40<Q/\ell_3<8$ (folds) and $|Q/\ell_4|<12$ (cusps), as a function of $\heff$ at $r=0.15$, evaluated at $t_\caustic$ for the folds and at $\Delta t=4\tau_4$ for the cusps; power laws $\propto\heff^{2/3}$ (folds, dashed) and $\propto\heff^{1/2}$ (cusps, dotted) through the smallest $\heff$.}
  \label{fig:universality}
\end{figure*}

\textit{Universal patterns.}---We insert Eqs.~\eqref{eq:S_phase} and \eqref{eq:S_amplitude} into Eq.~\eqref{eq:S_semiclassical} and change the integration variable to $s$, defined by $\mom_\ini=(\operatorname{sgn}S_k)^kp_ks$. Since $\lgau/\lnl=p_k/(2\zpmom)$, the ground-state amplitude becomes the Gaussian factor $\exp(-\lgau^2s^2/\lnl^2)$. The nonlinear term of the phase becomes $\operatorname{sgn}(S_k)^{k+1}s^k/k$, which is positive for $k=3$. The remaining case, $S_4<0$, follows by replacing $\psi(\pos,t)$ by $\psi(\pos,t)^*$, which leaves $\prob(\pos,t)$ unchanged. This yields Eq.~\eqref{eq:universal}, up to the position-dependent phase $\exp[i\totact(\pos,t;0)/\hbar]$, with $Q$ replaced by $\operatorname{sgn}(\mqq_\caustic S_k)Q$ and $\Delta t$ by $(\operatorname{sgn}S_k)^{k-1}\Delta t$. These are the sign changes mentioned in the main text. Hereafter, we take $\mqq_\caustic S_k>0$ and, for the cusp, $S_4>0$, so that no sign change is needed. The phase of the trajectory labeled by $s$ in Eq.~\eqref{eq:universal} is then
\begin{align}
  \varphi_k(s)=\frac{s^k}{k}-\frac{\Delta t\,s^2}{2\taunl}+\frac{Qs}{\lnl}.
  \label{eq:S_phik}
\end{align}
Note that, since $Q$ enters only through the factor $\exp(iQs/\lnl)$, Parseval's theorem guarantees that the state in Eq.~\eqref{eq:universal} is normalized. For the fold, shifting the integration variable by $-iu$, with the complex argument $u=\lgau^2/\ell_3^2+i\Delta t/(2\tau_3)$, gives the Gaussian--Airy function~\cite{Vallee2004}
\begin{align}
  \psi(\pos,t)\simeq\frac{(8\pi\lgau^2)^{1/4}}{\ell_3}\,e^{2u^3/3+uQ/\ell_3}\,\mathrm{Ai}\big(Q/\ell_3+u^2\big).
  \label{eq:S_GA}
\end{align}
For the cusp, the integral is a Pearcey integral, $\mathrm{Pe}(x,y)=\int\dd t\exp[i(t^4+xt^2+yt)]$~\cite{DLMF36}, with a complex argument, and $\psi(\pos,t)$ is the Gaussian--Pearcey function
\begin{align}
  \psi(\pos,t)\simeq\frac{(8\pi\lgau^2)^{1/4}}{\sqrt2\,\pi\ell_4}\,\mathrm{Pe}\big(2i\lgau^2/\ell_4^2-\Delta t/\tau_4,\sqrt2\,Q/\ell_4\big).
  \label{eq:S_GP}
\end{align}
For $\lgau\ll\lnl$, these reduce to the Airy and Pearcey functions~\cite{BerryUpstill1980, DLMF36}. For $\lgau\gg\lnl$, the Gaussian factor restricts the integral to $|s|\lesssim\lnl/\lgau$, where $\varphi_k(s)\simeq Qs/\lnl$, and $\prob(\pos,t)$ becomes a Gaussian of variance $\lgau^2$. Figure~\ref{fig:universality} compares these patterns with exact simulations of the four protocols of Fig.~\ref{fig:overview}.

\textit{Accuracy.}---Equation~\eqref{eq:universal} gives $\psi(\pos,t)$ up to a relative error $O(\epsilon)$. The error of $\prob(\pos,t)$ is in general of the same order, but it is $O(\epsilon^2)$ in two cases. The first is the fold at $t_\caustic$. Writing the wave function as $\psi+\delta\psi$, with $\psi$ given by Eq.~\eqref{eq:universal}, the first-order change of $\prob(\pos,t)$ is proportional to $\operatorname{Re}(\psi^*\delta\psi)$. At $t_\caustic$, $\psi$ is real, whereas the corrections of relative order $\epsilon$, which are even in $\mom_\ini$ for the phase and odd for the amplitude, give an imaginary $\delta\psi$. The second is a cusp in a potential that is symmetric under reflection about the reference trajectory, as for the grating and for libration about the potential minimum. The landing map is then odd and $\mqq(t;\mom_\ini)$ even in $\mom_\ini$, so that all corrections of relative order $\epsilon$ vanish, even away from $t_\caustic$. These are the scalings $\heff^{2/3}$ and $\heff^{1/2}$ of Fig.~\ref{fig:universality}(c).

\section{Thermal states, noise, and measurement}\label{sec:S_noise}

Here, we derive the blurred pattern stated in the main text, the decoherence length, Eq.~\eqref{eq:ld}, and the coherence parameter, Eq.~\eqref{eq:xi}. We include a thermal occupation $\nbar$ of the initial state, the momentum diffusion $D$ of the main text, and a finite resolution $\lmeas$ of the measurement. Near $t_\caustic$, all three act on the pattern as changes of the density matrix of the initial momenta.

\textit{Pairs of trajectories.}---Squaring Eq.~\eqref{eq:universal} turns $\prob(\pos,t)$ into a sum over pairs of trajectories, $s$ and $s'$,
\begin{align}
  \prob(\pos,t)=\frac{1}{2\pi\lnl}\int\dd s\dd s'F(s,s') \rho_0(s,s')\,e^{i[\varphi_k(s)-\varphi_k(s')]} ,
  \label{eq:S_Ppairs}
\end{align}
where $\rho_0(s,s') = \tilde\psi(s) \tilde\psi(s')^*$ is the density matrix of the ground state, with the amplitude $|\tilde\psi(s)|=(2/\pi)^{1/4}(\lgau/\lnl)^{1/2}\exp(-\lgau^2s^2/\lnl^2)$. We call $F(s,s')$ the decoherence function which accounts for the incoherent processes below, and is $F(s,s')=1$ for pure quantum dynamics. We express it in terms of the midpoint $\bar s=(s+s')/2$ and the chord $\Delta s=s-s'$ of the pair.

\textit{Initial thermal state.}---A thermal state of the trap with occupation $\nbar$, centered at $(\pos_s,0)$, is Gaussian, with momentum variance $(2\nbar+1)\zpmom^2$ and position variance $(2\nbar+1)\zppos^2$. Since Eq.~\eqref{eq:S_Ppairs} is linear in the initial density matrix, it suffices to replace $\rho_0(s,s')$ of the ground state by the density matrix of the thermal state, from which one identifies
\begin{align}
    F(s,s') = \frac{1}{\sqrt{2\nbar+1}}\exp\left[\frac{4\nbar}{2\nbar+1}\frac{\lgau^2}{\lnl^2}\bar{s}^2-\nbar\frac{\lgau^2}{\lnl^2}(\Delta s)^2\right].
\end{align}
A thermal occupation thus broadens the populations and suppresses the pairs of trajectories with long chords.

\textit{Momentum diffusion.}---A system evolving under the Hamiltonian $\Hop-f(t)\posop$, where $f(t)$ is a Gaussian white-noise force with zero mean and $\expect{f(t)f(t')}=D\delta(t-t')$, obeys, averaged over $f(t)$, the master equation
\begin{align}
  \partial_t\hat\rho=-\frac{i}{\hbar}[\Hop,\hat\rho]-\frac{D}{2\hbar^2}[\posop,[\posop,\hat\rho]].
  \label{eq:S_master}
\end{align}
Equivalently, it describes collisional decoherence in the long-wavelength limit~\cite{Joos1985}. In a given realization of $f(t)$, the state remains pure and is propagated by Eq.~\eqref{eq:S_propagator}. To first order in $f(t)$, the realization adds to $\action(\pos,t;\mom_\ini)$ the action
\begin{align}
  \action_\mathrm{d}(\pos,t;\mom_\ini)=\int_0^t\dd t'\,f(t')\pos(t'),
  \label{eq:S_noisy_action}
\end{align}
where $\pos(t')$ is the unperturbed trajectory launched with momentum $\mom_\ini$ that reaches $\pos$ at time $t$. The deflection of the trajectory by the force contributes only at second order, since the action is stationary under variations of the trajectory at fixed final position and initial momentum~\cite{Feynman2010}. Close to the caustic, this trajectory stays close to the reference trajectory $\poscl(t)$ and, to first order in $Q$ and $\mom_\ini$, reads
\begin{align}
  \pos(t')=\poscl(t')+\frac{\mqq(t')}{\mqq(t)}\,Q-\frac{R(t,t')}{\mqq(t)}\,\mom_\ini,
  \label{eq:S_lintraj}
\end{align}
which follows from $\pos(t')=\poscl(t')+\mqq(t')(\pos_\ini-\pos_s)+\mqp(t')\mom_\ini$ and the condition $\pos(t)=\pos$. Equation~\eqref{eq:S_lintraj} is linear in $\mom_\ini$ and contains no product of $Q$ and $\mom_\ini$. The noise action is thus linear in $\mom_\ini$, and the mixed derivative $\partial^2 \action_{\rm d}(\pos,t;\mom_\ini) / \partial\pos \partial \mom_\ini = 0$, so that the amplitude of Eq.~\eqref{eq:S_propagator} is unchanged. At $t_\caustic$, where $R(t_\caustic,t')=-\mqq_\caustic\mqp(t')$, its dependence on $\mom_\ini$ is
\begin{align}
  \action_\mathrm{d}(\pos,t_\caustic;\mom_\ini) - \action_\mathrm{d}(\pos,t_\caustic;0) =\mom_\ini\int_0^{t_\caustic}\dd t\, \mqp(t)f(t).
  \label{eq:S_noise_phase}
\end{align}
This action adds to the first term of Eq.~\eqref{eq:S_phase}, $Q\mom_\ini/\mqq_\caustic$, and thus replaces $Q$ by $Q+\mqq_\caustic\int_0^{t_\caustic}\dd t\,\mqp(t)f(t)$. Each realization of the force therefore displaces the pattern by $-\mqq_\caustic\int_0^{t_\caustic}\dd t\,\mqp(t)f(t)$, a Gaussian random variable. This is the sum of the displacements $-\mqq_\caustic\mqp(t)\delta\mom$ of Sec.~\ref{sec:S_universal} caused by the kicks $\delta\mom=f(t)\dd t$, and it is the same for all trajectories. Averaging the phase factor over the realizations gives the decoherence function
\begin{align}
  F(s,s')=\exp\left[-\left(\frac{\ldec}{\lnl}\right)^2\frac{(\Delta s)^2}{2}\right],
  \label{eq:S_F}
\end{align}
with the decoherence length of Eq.~\eqref{eq:ld},
\begin{align}
  \ldec^2=D\mqq_\caustic^2\int_0^{t_\caustic}\dd t\,\mqp(t)^2.
  \label{eq:S_lD}
\end{align}
Equation~\eqref{eq:S_F} equals $\exp[-(D/2\hbar^2)\int_0^{t_\caustic}\dd t\,\Delta\pos(t)^2]$, the decoherence factor of a superposition with separation $\Delta\pos(t)=\mqp(t)(\mom_\ini-\mom_\ini')$~\cite{OzorioDeAlmeida2003, Feynman2010}. Pairs of trajectories that separate more decohere more. Equation~\eqref{eq:S_F} describes any process that localizes the position in the long-wavelength limit, such as the scattering and the emission of photons with wavelengths larger than the separation of the trajectories~\cite{RomeroIsart2011}. Collisions with gas molecules are in the opposite limit and are not considered here.

\textit{Measurement.}---A position measurement with Gaussian resolution $\lmeas$ averages $\prob(\pos-\pos',t)$ over $\pos'$, Gaussian distributed with zero mean and variance $\lmeas^2$. Since the position enters Eq.~\eqref{eq:S_Ppairs} only through the phase factor $\exp(iQ\Delta s/\lnl)$, this average gives
\begin{align}
  F(s,s')=\exp\left[-\left(\frac{\lmeas}{\lnl}\right)^2\frac{(\Delta s)^2}{2}\right].
  \label{eq:S_Fm}
\end{align}

\textit{Blurred pattern.}---The decoherence functions of the three processes multiply. The total weight of a pair of trajectories in Eq.~\eqref{eq:S_Ppairs}, $\rho(s,s')\equiv\rho_0(s,s')F(s,s')$, is then
\begin{align}
  \rho(s,s')=\sqrt{\frac{2\zeta^2}{\pi}}\exp\left[-2\zeta^2\bar s^2-\frac{(\Delta s)^2}{2\xi^2}\right],
  \label{eq:S_Pblur}
\end{align}
with $\zeta^2=\lgau^2/[(2\nbar+1)\lnl^2]$ and $\xi$ given by Eq.~\eqref{eq:xi}, where $\lblur^2=\ldec^2+\lmeas^2$ is the blurring length. The ground state without noise and measurement error corresponds to $\zeta=\xi^{-1}=\lgau/\lnl$. The populations, $s=s'$, have a width of order $1/\zeta$, which the thermal occupation broadens. The parameter $\xi$ sets the range of the coherences in the chord variable $\Delta s$. Since interference requires coherence between different trajectories, $\xi$ controls the interference. Two trajectories interfere appreciably only if $|\Delta s|\lesssim\xi$, i.e., if their initial momenta differ by less than about $\xi p_k$. Moreover, $(\lnl/\xi)^2=(2\nbar+1)\lgau^2+\lblur^2$ is the variance of the refocused distribution in the thawed Gaussian approximation of the main text, broadened by the noise and the resolution. The two parameters obey $\xi\zeta\leq1$, and their product is the purity of the state with density matrix $\rho(s,s')$.

The pattern can also be written as a Gaussian convolution of a pure-state pattern. The Gaussian in the chord factorizes into $\exp[-\zeta^2(\Delta s)^2/2]$ and $\exp[-(\lblur^2+\ell_\mathrm{th}^2)(\Delta s)^2/(2\lnl^2)]$, with the thermal blur
\begin{align}
  \ell_\mathrm{th}^2=\lnl^2(\xi^{-2}-\zeta^2)-\lblur^2=\frac{4\nbar(\nbar+1)}{2\nbar+1}\lgau^2.
  \label{eq:S_blur}
\end{align}
Together with the populations, the first factor forms the density matrix of a ground state with $\lgau/\lnl$ replaced by $\zeta$. The second factor has the form of Eq.~\eqref{eq:S_Fm} and is a Gaussian convolution of variance $\lblur^2+\ell_\mathrm{th}^2$. Hence,
\begin{align}
  \prob(\pos,t) = \int\dd\pos'\,\frac{e^{-\pos'^2/[2(\lblur^2+\ell_\mathrm{th}^2)]}}{[2\pi(\lblur^2+\ell_\mathrm{th}^2)]^{1/2}}\, \prob_\zeta(\pos-\pos',t),
  \label{eq:S_conv}
\end{align}
where $\prob_\zeta(\pos,t)$ is $|\psi(\pos,t)|^2$ of Eq.~\eqref{eq:universal} with $\lgau^2$ replaced by $\lgau^2/(2\nbar+1)$, i.e., with $\lgau/\lnl$ replaced by $\zeta$. This pure state has the momentum spread of the thermal state, and is thus squeezed in position. The thermal state is a Gaussian mixture of such states, displaced in position, and $\ell_\mathrm{th}$ is the refocused spread of their centers. For the ground state, $\ell_\mathrm{th}=0$, and $\prob(\pos,t)$ is $|\psi(\pos,t)|^2$ convolved with a Gaussian of variance $\lblur^2$, as stated in the main text.

\section{Classical ensemble}\label{sec:S_classical}

Here, we derive the pattern of a classical ensemble with the same initial distribution, noise, and measurement. 

\textit{Classical ensemble.}---We write the quantum pattern, Eqs.~\eqref{eq:S_Ppairs} and \eqref{eq:S_Pblur}, as an integral over the midpoint $\bar s$ and the chord $\Delta s$. The former is weighted by the momentum distribution $\rho(\bar s,\bar s)$ of the initial state, and the latter by $\exp[-(\Delta s)^2/2\xi^2]$. Let $\mom_\ini=(\operatorname{sgn}S_k)^kp_k\bar s$ be the initial momentum of the midpoint trajectory. The stationary-phase condition of Eq.~\eqref{eq:S_phase} gives its landing position,
\begin{align}
    \poscl(t;\mom_\ini)=\poscl(t)+\frac{\Delta t}{\mqq_\caustic} \frac{\mom_\ini}{\mass}-\mqq_\caustic S_k \frac{\mom_\ini^{k-1}}{(k-1)!},
    \label{eq:S_Pcl_phys}
\end{align}
and the phase of a pair is odd in the chord,
\begin{align}
  \varphi_k(s)-\varphi_k(s')=\frac{\Delta s}{\lnl}\big[\pos-\poscl(t;\mom_\ini)\big]+O[(\Delta s)^3].
  \label{eq:S_phase_chord}
\end{align}
We define the classical limit as the one in which the coherence between different initial momenta vanishes, so that only short chords contribute and the cubic term can be dropped. The integral over the chord is then Gaussian, and
\begin{align}
  P_\mathrm{cl}(\pos,t)=\frac{\xi}{\sqrt{2\pi}\,\lnl}\int\dd\bar s\,\rho(\bar s,\bar s)\,\exp\left\{-\frac{\xi^2[\pos-\poscl(t;\mom_\ini)]^2}{2\lnl^2}\right\}.
  \label{eq:S_Pcl}
\end{align}
Since only chords $|\Delta s|\lesssim\xi$ contribute to Eq.~\eqref{eq:S_Ppairs}, the cubic term is of order $\xi^3$, and $\prob(\pos,t)\to P_\mathrm{cl}(\pos,t)$ for $\xi\to0$. This is indeed the distribution of a classical ensemble. Each particle lands at $\poscl(t;\mom_\ini)$, with $\mom_\ini$ drawn from the momentum distribution of the initial state, and is displaced by a Gaussian of variance $(\lnl/\xi)^2=(2\nbar+1)\lgau^2+\lblur^2$, which collects the refocused initial position spread, the noise, and the resolution.

\section{Airy pattern: fringes and their visibility}
\label{sec:S_airy}

Here, we derive an approximation to the Airy pattern and determine the number and visibility of its fringes.

\textit{Two-trajectory form.}---At $t_\caustic$, $\varphi_3(s)=s^3/3+Qs/\ell_3$. With the sign convention of Sec.~\ref{sec:S_universal}, the bright side of the fold is $Q<0$, where two trajectories land at each position, the stationary points $s=\pm s_\ast$, with $s_\ast\equiv(|Q|/\ell_3)^{1/2}$. Their phase difference is
\begin{align}
  \Delta\varphi(s_\ast) = \varphi_3(-s_\ast) - \varphi_3(s_\ast) = 4 s_\ast^3/3.
  \label{eq:S_dphi}
\end{align}
For $s_\ast\gtrsim1$, the two stationary points are well separated, and we evaluate the integrals over $s$ and $s'$ in Eq.~\eqref{eq:S_Ppairs} by stationary phase. The double integral becomes a sum over four pairs, two with $s'=s$, weighted by the populations, and two with $s'=-s$, weighted by the coherences. Since $\partial_s^2 \varphi_3(s)=2s$ has opposite signs at the two trajectories,
\begin{align}
  \prob(\pos,t_\caustic) \simeq \frac{\rho(s_\ast,s_\ast)+\rho(s_\ast,-s_\ast)\sin[\Delta\varphi(s_\ast)]}{\ell_3 s_\ast}.
  \label{eq:S_twotraj}
\end{align}
The first term is the classical contribution of the two trajectories, with the population $\rho(s_\ast,s_\ast)=(2\zeta^2/\pi)^{1/2}\exp(-2\zeta^2s_\ast^2)$. The second is their interference, weighted by the coherence of the pair, $\rho(s_\ast,-s_\ast)=(2\zeta^2/\pi)^{1/2}\exp(-2s_\ast^2/\xi^2)$, whose chord is $|\Delta s|=2s_\ast$.

\textit{Position and number of fringes.}---The maxima of Eq.~\eqref{eq:S_twotraj} occur at $\Delta\varphi(s_\ast)=2\pi(N+1/4)$. By Eq.~\eqref{eq:S_dphi}, the $N$th bright fringe lies at $s_\ast=s_N$, i.e., at $|Q|=\ell_3s_N^2$, with
\begin{align}
  s_N = \left[\frac{3\pi}{2}\left(N+\frac{1}{4}\right)\right]^{1/3},
  \label{eq:S_xN}
\end{align}
and $N=0$ for the main peak. It is formed by the two trajectories launched with momenta $\pm\mom_N$, with $\mom_N=p_3s_N$. We count a fringe if its coherence factor $\exp(-2s_\ast^2/\xi^2)$ is at least $e^{-2}$; that is, if $s_\ast\leq\xi$ or, equivalently, $|Q|\leq\xi^2\ell_3$. The number of fringes beyond the main peak is then the integer part of
\begin{align}
  N_\mathrm{f}=\frac{2}{3\pi}\,\xi^3-\frac14,
  \label{eq:S_Nf}
\end{align}
and the first fringe requires $\xi\geq\xi_1=(15\pi/8)^{1/3}\simeq1.8$. Since the prefactor of Eq.~\eqref{eq:S_twotraj} also decays as $1/s_\ast$, the outermost fringes counted by Eq.~\eqref{eq:S_Nf} are weak, so that this count overestimates the number of clearly resolved fringes for large $\xi$.

\textit{Fringe visibility.}---We define the visibility as the ratio of the interference term to the classical one in Eq.~\eqref{eq:S_twotraj},
\begin{align}
  \visibility(s_\ast) = \exp[-2(\xi^{-2}-\zeta^2)s_\ast^2]=\exp\left[-\frac{2(\lblur^2+\ell_\mathrm{th}^2)s_\ast^2}{\ell_3^2}\right],
  \label{eq:S_vis}
\end{align}
where we used Eq.~\eqref{eq:S_blur}. The visibility is thus set by the variance of the Gaussian convolution of Eq.~\eqref{eq:S_conv} alone. For the ground state, $\ell_\mathrm{th}=0$, and it is $\exp[-2(\lblur/\ell_3)^2|Q|/\ell_3]$. For momentum diffusion as the only incoherent process, it is the decoherence function of Eq.~\eqref{eq:S_F} at the chord $|\Delta s|=2s_\ast$,
\begin{align}
    \visibility(s_\ast) = \exp\left[-\frac{D}{2\hbar^2}\int_0^{t_\caustic} \dd t\, \Delta\pos(t)^2\right],
    \label{eq:S_visD}
\end{align}
with $\Delta\pos(t)=2|\mqp(t)|p_3s_\ast$ the separation of the two interfering trajectories.

\section{Protocols}\label{sec:S_protocols}

The quantities of Table~\ref{tab:S_scales} follow from four classical quantities of the reference trajectory, $t_\caustic$, $\mqq_\caustic$, $S_k$, and $\int_0^{t_\caustic}\dd t\,\mqp(t)^2$. In general, they require integrating Eqs.~\eqref{eq:S_linear} and \eqref{eq:S_Xn_eom} along the reference trajectory. Pulsed protocols and releases from rest in a static potential admit closed forms, collected in Table~\ref{tab:S_protocols} and derived below.

\begin{table*}[t]
  \caption{Classical data of pulsed and turning-point protocols (top) and of the four protocols of Fig.~\ref{fig:overview} (bottom). Pulse: free evolutions of durations $t_1$ and $t_2$, related by Eq.~\eqref{eq:S_lens}, around a pulse with time-integrated potential $U(\pos)=\tau\pot_p(\pos)$ (Sec.~\ref{sec:S_pulsed}). Turning point: release from rest at $\pos_s$ in a static potential and refocusing at the next turning point $\pos_r$, with the time $T(E)$ between successive turning points of the orbit of energy $E$, $E_0=\pot(\pos_s)$, and the action $J$ of the excursion from $\pos_s$ to $\pos_r$; symmetric: $\pot'(\pos_r)=-\pot'(\pos_s)$ (Sec.~\ref{sec:S_turning}). Double well: release at $\pos_s$, with $\pos_r=(2d^2-\pos_s^2)^{1/2}$ and $\kappa=(1-\pos_s^2/\pos_r^2)^{1/2}$. Libration: release from rest at $\theta_s$, with $\chi(\theta_s)$ of Eq.~\eqref{eq:S_lib_chi}.}
  \label{tab:S_protocols}
  \begin{ruledtabular}
  \begin{tabular}{lccccc}
    Protocol & $k$ & $t_\caustic$ & $\mqq_\caustic$ & $S_k$ & $\ldec^2/D$\\
    \colrule
    Pulse & 3 or 4 & $t_1+t_2$ & $-t_2/t_1$ & $-(t_1/\mass)^kU^{(k)}(\pos_s)$ & $t_2^2(t_1+t_2)/(3\mass^2)$\\
    Turning point & 3 & $T(E_0)$ & $\pot'(\pos_s)/\pot'(\pos_r)$ & $[\pot'(\pos_r)^2-\pot'(\pos_s)^2]/[\mass\pot'(\pos_s)^3]$ & $J(E_0)/[\mass\pot'(\pos_r)^2]$\\
    Symmetric turning point & 4 & $T(E_0)$ & $-1$ & $3T'(E_0)/\mass^2$ & $J(E_0)/[\mass\pot'(\pos_r)^2]$\\
    \colrule
    Cubic pulse, Fig.~\ref{fig:overview}(a) & 3 & $t_1+t_2$ & $-t_2/t_1$ & $-6t_1^2(t_1+t_2)/(\mass^2\ell t_2)$ & $t_2^2(t_1+t_2)/(3\mass^2)$\\
    Double well, Fig.~\ref{fig:overview}(b) & 3 & $\sqrt2d\mathrm{K}(\kappa)/(\pos_r\freq)$ & $-\pos_s/\pos_r$ & $-2d^2/(\mass^2\freq^2\pos_s^3)$ & $4\sqrt2d^3[d^2\mathrm{E}(\kappa)-\pos_s^2\mathrm{K}(\kappa)]/(3\mass^2\freq^3\pos_r^5\kappa^4)$\\
    Grating, Fig.~\ref{fig:overview}(c) & 4 & $t_1+t_2$ & $-t_2/t_1$ & $t_1^3(t_1+t_2)/(\mass^3d^2t_2)$ & $t_2^2(t_1+t_2)/(3\mass^2)$\\
    Libration, Fig.~\ref{fig:overview}(d) & 4 & $2\mathrm{K}(\sin\theta_s)/\freq$ & $-1$ & $6\chi(\theta_s)/(I^3\freq^3)$ & $2\chi(\theta_s)/(I^2\freq^3)$\\
  \end{tabular}
  \end{ruledtabular}
\end{table*}

\subsection{Pulses between free flights}\label{sec:S_pulsed}

The particle evolves freely for a time $t_1$, receives a pulse $\pot_p(\pos)$ of duration $\tau$, and evolves freely for a time $t_2$. We assume the pulse to be impulsive, so that it changes the momentum by $-U'(\pos)$ without displacing the particle, where $U(\pos)=\tau\pot_p(\pos)$ and $U^{(n)}(\pos)$ denotes its $n$th derivative. The trajectory launched with momentum $\mom_\ini$ reaches the pulse at $\poscl(t_1;\mom_\ini)=\pos_s+t_1\mom_\ini/\mass$ and, at $t_1+t_2$, is at
\begin{align}
  \poscl(t_1+t_2;\mom_\ini)=\pos_s+\frac{(t_1+t_2)\mom_\ini}{\mass}-\frac{t_2}{\mass}U'\big(\poscl(t_1;\mom_\ini)\big).
  \label{eq:S_pulse_map}
\end{align}
The state refocuses when the derivative of Eq.~\eqref{eq:S_pulse_map} with respect to $\mom_\ini$ vanishes at $\mom_\ini = 0$. This occurs at $t_\caustic=t_1+t_2$ if
\begin{align}
  t_2=\frac{t_1}{U''(\pos_s)t_1/\mass-1}.
  \label{eq:S_lens}
\end{align}
The derivative of Eq.~\eqref{eq:S_pulse_map} with respect to $\pos_s$ then gives $\mqq_\caustic=1-t_2U''(\pos_s)/\mass=-t_2/t_1$. The refocused initial state is inverted and rescaled by $t_2/t_1$. Equation~\eqref{eq:S_lD} gives $\ldec^2=D t_2^2(t_1+t_2)/(3\mass^2)$, and a random, position-independent part of the kick, with variance $\expect{\delta\mom^2}$, adds $(t_2/\mass)^2\expect{\delta\mom^2}$ to it. The higher-order terms of Eq.~\eqref{eq:S_pulse_map} in $\mom_\ini$ give $X_n(t_\caustic)=-(t_2/\mass)(t_1/\mass)^nU^{(n+1)}(\pos_s)$, so that, by Eq.~\eqref{eq:S_Sk_X},
\begin{align}
  S_k=-\left(\frac{t_1}{\mass}\right)^kU^{(k)}(\pos_s).
  \label{eq:S_pulse_Sk}
\end{align}
Equivalently, the integral of Eq.~\eqref{eq:Sk} reduces to the instant of the pulse, where $\poscl(t_1)=\pos_s$ and $\mqp(t_1)=t_1/\mass$. For $k=4$, the second term of Eq.~\eqref{eq:S_S4} vanishes, since $X_2(t)$ vanishes at this instant. The three stages have a simple interpretation. The first free evolution maps the momentum spread of the initial state onto the width $t_1\zpmom/\mass$ at the pulse. The anharmonic part of the pulse imprints a phase that varies by order one over $t_1p_k/\mass$. Fringes thus require the state at the pulse to extend over this length, $\lgau\lesssim\lnl$. The second free evolution rescales positions by $t_2/t_1$, which enlarges $\lnl$ and $\lgau$ alike. This helps against a finite resolution $\lmeas$ but leaves their ratio unchanged.

\textit{Cubic pulse.}---For $\pot_p=\mass\freq_p^2(\pos^2/2+\pos^3/\ell)$ and $\pos_s=0$, the protocol of Fig.~\ref{fig:overview}(a), $U''(0)=\tau\mass\freq_p^2$ and $U'''(0)=6\tau\mass\freq_p^2/\ell$. Equation~\eqref{eq:S_lens} gives the refocusing condition $\tau\freq_p^2=(t_1+t_2)/(t_1t_2)$, and Eq.~\eqref{eq:S_pulse_Sk} gives $S_3=-6t_1^2(t_1+t_2)/(\mass^2\ell t_2)$. Hence, $\ell_3=(t_2/\mass)[\hbar^2|U'''(0)|/2]^{1/3}$ and $\lgau/\ell_3=(\mass\zppos/t_1)[2/(\hbar^2|U'''(0)|)]^{1/3}$, in agreement with Ref.~\cite{Neumeier2024}.

\textit{Grating.}---For $\pot_p=-V_0\cos(\pos/d)$ and $\pos_s=0$ at a minimum of the pulse potential, the protocol of Fig.~\ref{fig:overview}(c), $U''(0)=\tau V_0/d^2$, $U'''(0)=0$, and $U''''(0)=-\tau V_0/d^4$. The trajectories form a cusp at $t_\caustic$, with $S_4=\tau V_0 t_1^4/(\mass d)^4$ and $\ell_4=(t_2/\mass)[\hbar^3\tau V_0/(6d^4)]^{1/4}$. The Taylor expansion of $U(\pos)$ about $\pos_s$ only needs to hold for the trajectories that form the pattern, not for the whole state. A state that covers several minima, as in Fig.~\ref{fig:overview}(c), is refocused by each minimum into its own cusp, all at $t_\caustic$ and separated by $2\pi d(1+t_2/t_1)$. After $t_\caustic$, the patterns of neighboring wells eventually overlap and interfere. This coherent sum, which underlies the Talbot physics of near-field interferometry~\cite{Berry1999, Hornberger2012}, is beyond our local description.

\subsection{Turning-point protocols}\label{sec:S_turning}

\textit{Refocusing.}---Let $\pot(\pos)$ be static, and let the particle be released from rest at $\pos_s$, where $\pot'(\pos_s)\neq0$. Differentiating the equation of motion, $\mass\ddot\poscl(t)=-\pot'(\poscl(t))$, in time shows that the velocity of the reference trajectory obeys Eq.~\eqref{eq:S_linear}, with $\dot\poscl(0)=0$ and $\mass\ddot\poscl(0)=-\pot'(\pos_s)$. Hence,
\begin{align}
  \mqp(t)=-\frac{\bar\mom(t)}{\mass\pot'(\pos_s)},
  \label{eq:S_autonomous}
\end{align}
with $\bar\mom(t)$ the momentum of the reference trajectory. A small initial momentum thus only shifts the trajectory in time. The state is most expanded where the reference trajectory is fastest, i.e., at the minimum $\pos_\mathrm{min}$ of the potential along its orbit. By energy conservation, with $E_0=\pot(\pos_s)$,
\begin{align}
  \max_t|\mqp(t)|=\frac{\sqrt{2\mass(E_0-\pot(\pos_\mathrm{min}))}}{\mass|\pot'(\pos_s)|}.
  \label{eq:S_tp_Bmax}
\end{align}
A weak initial force and a deep potential thus produce a large delocalization. The state refocuses at the turning points of the reference trajectory, where $\bar\mom(t)=0$. At the first one, $\pos_r\equiv\poscl(t_\caustic)$, Eq.~\eqref{eq:S_autonomous} gives $\mass\dot\mqp(t_\caustic)=\pot'(\pos_r)/\pot'(\pos_s)$, and hence $\mqq_\caustic=\pot'(\pos_s)/\pot'(\pos_r)$. Inserting Eq.~\eqref{eq:S_autonomous} into Eq.~\eqref{eq:S_lD} and using $\bar\mom(t)^2\dd t=\mass\bar\mom(t)\dd\poscl(t)$ gives
\begin{align}
  \ldec^2=\frac{DJ(E_0)}{\mass\pot'(\pos_r)^2},
  \label{eq:S_tp_noise}
\end{align}
where $J(E_0)=\int_{\pos_s}^{\pos_r}\dd\pos\,\bar\mom(\pos)$ is the abbreviated action of the reference trajectory between its turning points $\pos_s$ and $\pos_r$. Noise thus acts mainly while the particle is fast, since a kick changes the energy, and hence the turning point, in proportion to the speed.

\textit{Action coefficients.}---In a static potential, energy conservation and time-translation invariance give the action coefficients without integrating Eq.~\eqref{eq:S_Xn_eom}. The trajectory launched from $\pos_s$ with momentum $\mom_\ini$ moves on the orbit of energy $E_0+\delta E$, with $\delta E=\mom_\ini^2/(2\mass)$, and passes the turning point of this orbit near $\pos_s$ at the time $t_0=\mom_\ini/\pot'(\pos_s)$, up to corrections of order $\mom_\ini^3$. Let $T(E)$ be the time between the turning points of the orbit of energy $E$, with $t_\caustic=T(E_0)$. The trajectory reaches its turning point near $\pos_r$, where the potential equals its energy, at the time $t_0+T(E_0)+T'(E_0)\delta E$. A higher energy thus moves this turning point outward by $\delta E/\pot'(\pos_r)$ and shifts the arrival by $T'(E_0)\delta E$. Near it, the trajectory is a parabola in time, and at $t_\caustic$ it is at
\begin{align}
  \poscl(t_\caustic;\mom_\ini)=\pos_r+\frac{\delta E}{\pot'(\pos_r)}-\frac{\pot'(\pos_r)}{2\mass}\left[t_0+T'(E_0)\delta E\right]^2,
  \label{eq:S_tp_landing_t0}
\end{align}
to third order in $\mom_\ini$. With $t_0=\mom_\ini/\pot'(\pos_s)$ and $\mom_\ini^2=2\mass\delta E$, this becomes
\begin{align}
  \poscl(t_\caustic;\mom_\ini)-\pos_r=\left[\frac{\pot'(\pos_s)^2-\pot'(\pos_r)^2}{\pot'(\pos_r)\pot'(\pos_s)^2}-\frac{\pot'(\pos_r)T'(E_0)\mom_\ini}{\mass\pot'(\pos_s)}\right]\delta E.
  \label{eq:S_tp_landing}
\end{align}
By Eq.~\eqref{eq:S_Sk_X}, the first term gives
\begin{align}
  S_3=\frac{\pot'(\pos_r)^2-\pot'(\pos_s)^2}{\mass\pot'(\pos_s)^3}.
  \label{eq:S_tp_S3}
\end{align}
A generic release thus produces a fold, which originates in the different slopes of the potential at the two turning points. For a reflection-symmetric orbit, $\pot'(\pos_r)=-\pot'(\pos_s)$, so that $\mqq_\caustic=-1$, the first term vanishes, and the second term gives a cusp with
\begin{align}
  S_4=\frac{3T'(E_0)}{\mass^2}.
  \label{eq:S_tp_S4}
\end{align}
The action coefficient $S_4$ is set by the dispersion of the excursion time with energy. Since $J'(E)=T(E)$, the action of the excursion fixes all classical data of a symmetric turning-point protocol, $t_\caustic=J'(E_0)$, $S_4=3J''(E_0)/\mass^2$, and $\ldec^2=DJ(E_0)/[\mass\pot'(\pos_r)^2]$.

\textit{Double well.}---In the double well of Fig.~\ref{fig:overview}(b), $\pot(\pos)=(\mass\freq^2/2)[-\pos^2+\pos^4/(2d^2)]$, the particle is released at $\pos_s$, between the barrier top and the right minimum, $0<\pos_s<d$~\cite{RodaLlordes2024}. The reference trajectory oscillates between $\pos_s$ and $\pos_r=(2d^2-\pos_s^2)^{1/2}$,
\begin{align}
  \poscl(t)=\pos_r\operatorname{dn}\!\big(\pos_r\freq t/(\sqrt2d)+\mathrm{K}(\kappa),\kappa\big),
  \label{eq:S_dw_traj}
\end{align}
where $\operatorname{dn}$ is a Jacobi elliptic function of modulus $\kappa=(1-\pos_s^2/\pos_r^2)^{1/2}$ and $\mathrm{K}$ is the complete elliptic integral of the first kind. It reaches $\pos_r$ at $\freq t_\caustic=\sqrt2\,d\mathrm{K}(\kappa)/\pos_r$. The slopes at the turning points, $\pot'(\pos_s)=-\mass\freq^2\pos_s(d^2-\pos_s^2)/d^2$ and $\pot'(\pos_r)=\mass\freq^2\pos_r(d^2-\pos_s^2)/d^2$, give $\mqq_\caustic=-\pos_s/\pos_r$ and, by Eq.~\eqref{eq:S_tp_S3}, $S_3=-2d^2/(\mass^2\freq^2\pos_s^3)$. Hence, $\ell_3=\heff^{2/3} d^2/\pos_r$ and $\lgau=(\pos_s/\pos_r)\zppos$. The reference trajectory passes the potential minimum $\pos=d$, and Eq.~\eqref{eq:S_tp_Bmax} gives $\max_t|\mqp(t)|=d/(\sqrt2\mass\freq\pos_s)$, in agreement with Ref.~\cite{RodaLlordes2024}. Since $\mqq_\caustic S_3>0$, no sign change is needed, and the fringes, at $Q<0$, lie inside the outer turning point. Releasing closer to the barrier top lowers $\lgau/\ell_3\propto\pos_s$ and produces more fringes, at the cost of a longer protocol, $\freq t_\caustic\simeq\log(4\sqrt2d/\pos_s)$.

Both $t_\caustic$ and the abbreviated action follow from the factorization $E_0-\pot(\pos)=\mass\freq^2(\pos^2-\pos_s^2)(\pos_r^2-\pos^2)/(4d^2)$, so that $\bar\mom(\pos)=\mass\freq[(\pos^2-\pos_s^2)(\pos_r^2-\pos^2)]^{1/2}/(\sqrt2\,d)$. With the standard elliptic integrals $\int_{\pos_s}^{\pos_r}\dd\pos\,[(\pos^2-\pos_s^2)(\pos_r^2-\pos^2)]^{-1/2}=\mathrm{K}(\kappa)/\pos_r$ and $\int_{\pos_s}^{\pos_r}\dd\pos\,[(\pos^2-\pos_s^2)(\pos_r^2-\pos^2)]^{1/2}=\pos_r[(\pos_s^2+\pos_r^2)\mathrm{E}(\kappa)-2\pos_s^2\mathrm{K}(\kappa)]/3$, one recovers $t_\caustic=\int_{\pos_s}^{\pos_r}\dd\pos\,\mass/\bar\mom(\pos)$ above and obtains
\begin{align}
  J(E_0)=\frac{\sqrt2\,\mass\freq\pos_r}{3d}\left[d^2\mathrm{E}(\kappa)-\pos_s^2\mathrm{K}(\kappa)\right],
  \label{eq:S_dw_J}
\end{align}
where we used $\pos_s^2+\pos_r^2=2d^2$. By Eq.~\eqref{eq:S_tp_noise}, it gives the decoherence length of Table~\ref{tab:S_protocols}. Here, $\mathrm{K}$ and $\mathrm{E}$ are the complete elliptic integrals of the first and second kind with modulus $\kappa$.

\textit{Libration.}---A rotor with moment of inertia $I$ in a linearly polarized tweezer librates in the alignment potential $\pot(\theta)=(I\freq^2/2)\sin^2\theta$, where $\theta$ is the angle between the rotor axis and the polarization, as shown in Fig.~\ref{fig:overview}(d). The librations of a levitated nanorotor have been cooled to the quantum ground state~\cite{Troyer2026}. The angle $\theta$ replaces $\pos$, $I$ replaces $\mass$, $d=1\,$rad, and $\heff=\hbar/(I\freq)$. The potential is symmetric about its minimum, so that the slopes at the two turning points of every orbit are opposite. Hence, $\mqq_\caustic=-1$, $S_3=0$, and librations produce cusps. For a release from rest at $\theta_s\in[0,\pi/2)$, the reference trajectory is $\sin\bar\theta(t)=\sin\theta_s\operatorname{cd}(\freq t,\sin\theta_s)$, with $\operatorname{cd}$ a Jacobi elliptic function. It reaches the turning point $-\theta_s$ at $\freq t_\caustic=2\mathrm{K}(\sin\theta_s)$, and Eq.~\eqref{eq:S_tp_Bmax} gives $\max_t|\mqp(t)|=1/(I\freq\cos\theta_s)$. The orbit released at $\theta_s$ has the energy $\pot(\theta_s)$, so that $T'(E_0)=\partial_{\theta_s}t_\caustic/\pot'(\theta_s)$, and Eq.~\eqref{eq:S_tp_S4} gives $S_4=6\chi(\theta_s)/(I^3\freq^3)$, with
\begin{align}
  \chi(\theta_s)=\frac{1}{\sin^2\theta_s}\left[\frac{\mathrm{E}(\sin\theta_s)}{\cos^2\theta_s}-\mathrm{K}(\sin\theta_s)\right]
  \label{eq:S_lib_chi}
\end{align}
and $\mathrm{E}$ the complete elliptic integral of the second kind. The case $\theta_s=0$, where the reference trajectory stays at the potential minimum and $\pot'(\theta_s)=0$, follows as the limit $\theta_s\to0$ of these expressions. Hence, $\ell_4 = \heff^{3/4} \chi(\theta_s)^{1/4}$, $\tau_4=[\heff\chi(\theta_s)]^{1/2}/\freq$, $\lgau=\theta_{\rm zp}$, and $(\lgau/\ell_4)^2=[\freq/(2\trapfreq)][\heff\chi(\theta_s)]^{-1/2}$. Equation~\eqref{eq:S_tp_noise}, with $J(E_0)=2I\freq[\mathrm{E}(\sin\theta_s)-\cos^2\theta_s\,\mathrm{K}(\sin\theta_s)]$, gives $\ldec^2=2D\chi(\theta_s)/(I^2\freq^3)$, with $D$ the strength of the torque noise. The function $\chi(\theta_s)$ grows from $\pi/4$ at $\theta_s=0$ and diverges as $1/\cos^2\theta_s$ toward the separatrix, $\theta_s\to\pi/2$. Releasing farther from the minimum thus lowers $(\lgau/\ell_4)^2\propto\chi(\theta_s)^{-1/2}$ but raises $(\ldec/\ell_4)^2\propto\chi(\theta_s)^{1/2}$.

\bibliography{bibliography}